\documentclass[11pt,a4paper]{article}
\pdfoutput=1

\usepackage{jheppub}
\usepackage{rotating}
\usepackage{textcomp}
\newcommand{\mytexttilde}{\raisebox{0.5ex}{\texttildelow}}
\usepackage{wrapfig}
\usepackage{amsfonts}
\usepackage{amsmath}
\usepackage{slashed}
\usepackage{amssymb}
\usepackage{latexsym}
\usepackage{multirow}
\usepackage{hyperref}
\usepackage{enumitem}
\hypersetup{colorlinks=true,citecolor=red,linkcolor=magenta,urlcolor=blue}
\usepackage[caption=false]{subfig}
\usepackage{relsize}
\usepackage{booktabs}
\usepackage{cleveref}
\usepackage{fancyhdr}
\usepackage{comment}
\usepackage{float}
\usepackage{graphicx}
\usepackage{microtype}
\usepackage{tabularx}
\usepackage{xcolor}
\usepackage[bottom]{footmisc}
\usepackage{orcidlink}
\usepackage{tikz}
\usepackage{tikz-feynman}
\usetikzlibrary{arrows,arrows.meta,shapes,positioning,calc,backgrounds}
\usetikzlibrary{fadings,shapes.arrows,shadows}
\usetikzlibrary{decorations.markings}
\usetikzlibrary{decorations.pathmorphing}
\usetikzlibrary{decorations.text}
\usetikzlibrary{shapes.misc,shapes.geometric}

\preprint{\texttt{DESY-26-180, OU-HET-1338}}

\crefname{section}{Sec.}{Secs.}
\crefname{figure}{Fig.}{Figs.}
\crefname{equation}{Eqn.}{Eqns.}
\crefname{table}{Tab.}{Tabs.}

\title{ 
Prospects for Higgs Pair Production at
$\mu$TRISTAN 
}

\abstract{
We explore the physics reach of Higgs pair production processes at the proposed $\mu$TRISTAN 
collider. We analyse the prospects of Higgs pair production via weak boson fusion both for $e^- \mu^+$ collisions and $\mu^+ \mu^+$ collisions, as well as for Higgs pair production with an associated $W^+$ boson from $\mu^+ \mu^+$ collisions. We investigate in this context the simultaneous determination of the coupling modifiers of two Higgs bosons and two vector bosons ($\kappa_{2Z/2W}$) and of the trilinear Higgs-boson self-coupling ($\kappa_{\lambda}$). Our results illustrate that the $\mu$TRISTAN 
collider, taking into account different possible variants of it, can provide complementary reach to the HL-LHC, especially constraining the quartic gauge-Higgs couplings at the percent level. Additionally, through different processes, 
$\mu$TRISTAN has sensitivity to independently constrain $\kappa_{2W}$ and $\kappa_{2Z}$,
probing in this way new physics scenarios with phenomenologically viable  custodial isospin-breaking effects.}
\author[a]{Yu Hamada~\orcidlink{0000-0002-0227-5919},}
\author[b]{Wrishik Naskar~\orcidlink{0000-0002-4357-8991},}
\author[b,c]{Georg Weiglein}

\affiliation[a]{Department of Physics, The University of Osaka,
Machikaneyama-cho, Toyonaka, Osaka 560- 0043, Japan}
\affiliation[b]{Deutsches Elektronen-Synchrotron DESY, Notkestr.~85, 22607 Hamburg, Germany}
\affiliation[c]{Institut f\"ur Theoretische Physik, Universit\"at Hamburg, Luruper Chaussee 149, 22761 Hamburg, Germany}
\emailAdd{yu.hamada@het.phys.sci.osaka-u.ac.jp}
\emailAdd{wrishik.naskar@desy.de}
\emailAdd{georg.weiglein@desy.de}
\begin{document}
\maketitle
\flushbottom

\section{Introduction}
\label{sec:intro}
The Higgs-boson discovery 
at the Large Hadron Collider (LHC) in 2012~\cite{ATLAS:2012yve,CMS:2012qbp} was 
a crucial step towards an understanding of 
the mechanism of electroweak symmetry breaking (EWSB). The measurements of the properties of the observed Higgs boson at 125~GeV, $h$, that have been carried out during the last years with increasing precision have provided important 
information about its interactions.
At the present level of experimental and theoretical uncertainties the measurements agree with the predictions of the Standard Model of particle physics (SM), but they are also compatible with a wide range of extensions of the SM. While the experimental results indicate the existence of a Higgs potential as a key ingredient of the EWSB mechanism, the actual form of the Higgs potential that is realised in nature and the underlying physics giving rise to it have remained largely unknown so far. Progress in exploring the Higgs potential relies on the determination of the self-interactions of the observed Higgs boson as well as on searches for possible contributions of additional Higgs bosons. Direct information on the trilinear and quartic self-couplings of the observed Higgs boson
requires the production of multiple Higgs bosons, with gluon fusion Higgs pair production (ggF) at the LHC providing the most direct probe of the Higgs trilinear self-coupling. However, the very small di-Higgs production rate at the LHC and its High-Luminosity extension (HL-LHC) makes the precise determination of multi-Higgs couplings challenging. 
The achievable sensitivity to the trilinear self-coupling of the observed Higgs boson is also affected by the limited information on other couplings entering the Higgs pair production process such as the $hhVV$ coupling, where $V = W^\pm, Z$, and an effective $hhtt$ coupling. The dependence on the latter can in particular have a large impact at the LHC~\cite{ATLAS:2024ish,CMS:2025ngq}.
Beyond the HL-LHC it is important to assess the capabilities
of proposed future colliders 
regarding their
sensitivity to Higgs pair production, as additional information obtained in this way may be
essential for probing the Higgs potential and testing the mechanism of EWSB beyond the single-Higgs programme.

The phenomenological interpretations of the measurements of the properties and the couplings of the detected Higgs boson are often
performed in the so-called ``$\kappa$-framework"~\cite{LHCHiggsCrossSectionWorkingGroup:2012nn,LHCHiggsCrossSectionWorkingGroup:2013rie}, where the Higgs couplings are expressed in terms of modifiers relative to their SM predictions. 
The trilinear Higgs self-coupling 
of the detected Higgs boson, $h$,
 which is a pivotal ingredient for determining the shape
 of the Higgs potential, is parametrised in terms of the modifier $\kappa_\lambda$,
\begin{equation}
    \kappa_\lambda = \frac{\lambda_{hhh}}{\lambda_{hhh}^{\text{SM,(0)}}},
\end{equation}
where $\lambda_{hhh}$ and $\lambda_{hhh}^{\mathrm{SM},(0)}$ denote the trilinear Higgs self-coupling and its corresponding tree-level SM prediction, respectively. The combined ATLAS and CMS searches for Higgs pair production through ggF using the full Run-2 dataset constrain the modifier to $\kappa_\lambda\in[-0.71,6.1]$ 
at 95\% confidence level (CL)~\cite{CMS:2026nuu} 
based on the assumption that all other coupling modifiers are set to their SM values. The sensitivity to $\kappa_\lambda$ is expected to improve with the upcoming Run~3 results and at the HL-LHC,
with further improvements anticipated at such future colliders where Higgs pair production processes can be studied with greater precision.
 
Among various proposed machines, $\mu$TRISTAN~\cite{Hamada:2022mua} offers 
interesting 
prospects, combining advantages of proposed
$e^+ e^-$ Higgs factories with the high energy achievable with a muon beam, while the technical feasibility of its $e^-\mu^+$ or $\mu^+\mu^+$
configurations should be advantageous compared to the proposed 
muon collider options 
for $\mu^-\mu^+$ collisions~\cite{InternationalMuonCollider:2025sys}. 
The key technology of $\mu$TRISTAN is the production of ultra-cold positive muons, which enables extremely low emittance and hence high luminosity for a $\mu^+$ beam.
This technology has already been developed at J-PARC~\cite{Abe:2019thb,Aritome:2024rlu}, 
see also Ref.~\cite{Sakaki:2026uvl} for a quantitative estimate for the production rate in a configuration optimised for $\mu$TRISTAN.
The asymmetric $e^-\mu^+$
configuration 
of $\mu$TRISTAN
provides access to single Higgs production close to threshold, while extended running at higher energies would via weak-boson fusion production provide access to rarer processes such as Higgs pair production.

While the detailed physics reach of $\mu$TRISTAN is still under investigation, it follows as a qualitative feature
from the setup of $\mu$TRISTAN that even with moderate centre-of-mass energies single-Higgs production can be studied with high precision~\cite{Hamada:2022mua,Hamada:2024ojj,Lu:2020dkx}, benefiting from the clean environment typical 
for lepton colliders. At higher energies and with sufficiently large integrated luminosity, di-Higgs production can become accessible. 
As explained above, this process is of particular interest since it
probes the structure
of the Higgs sector in ways that cannot be achieved with single-Higgs measurements alone. The combination of well-controlled initial states and relatively small hadronic backgrounds gives $\mu$TRISTAN a potentially distinctive role in the global programme of mapping the shape of the Higgs potential that is realised in nature and exploring the underlying 
dynamics giving rise to it.

In this paper we investigate the prospects for probing the Higgs pair production process at $\mu$TRISTAN, considering
its different proposed
collider configurations, 
and we assess its capabilities for constraining
the shape of the Higgs potential. As a consequence of
the asymmetric configuration of $\mu$TRISTAN, the possible processes for Higgs pair production all proceed via
weak boson fusion (WBF), 
where the coupling modifier $\kappa_\lambda$ for the trilinear Higgs self-coupling enters in combination with
the $hVV$ and $hhVV$ couplings, where $V = W^\pm, Z$. 
Since the $hVV$ coupling 
is constrained by single Higgs production processes, we focus
in our analysis on the simultaneous determination of the coupling modifier involving two gauge bosons and two Higgs bosons,
\begin{equation}
\kappa_{2V} = \frac{g_{hhVV}}{g_{hhVV}^{\text{SM},(0)}},
\end{equation}
and $\kappa_\lambda$. 
At present $\kappa_{2V}$ is constrained primarily from WBF Higgs pair production at the LHC, assuming that all the remaining coupling modifiers take their SM values, to the observed range of $\kappa_{2V} \in [0.73,1.3]$ at $95\%$ CL
and
$\kappa_{2V} \in [0.87,1.16]$ at $68\%$ CL
obtained from the Run~2 combination of ATLAS and CMS~\cite{CMS:2026nuu}.
It is interesting to note that the latter result
already reaches the expected precision anticipated in the projections for the HL-LHC 
using the ``S2 scenario'' as an assumption for future improved theoretical uncertainties~\cite{ATLAS:2025eii}. 
In view of the analysis improvements that have already been achieved at Run~3 of the LHC, see e.g.\ 
a recent CMS result in the 4$b$ channel based on partial Run~3 data~\cite{CMS:2026znu}, it can be expected that the accuracy reachable at the HL-LHC will improve on the above-mentioned projection.
While at the LHC (and future hadron colliders) $\kappa_{2V}$ enters the determination of $\kappa_\lambda$ only via the sub-dominant WBF channel at lowest order, so that the determination of $\kappa_\lambda$ is mainly limited by possible contributions to the effective $hhtt$ coupling (expressed through the coupling modifier $\kappa_{tt}$), at $\mu$TRISTAN, where $\kappa_{tt}$ does not enter at lowest order, it is crucial to take into account the dependence on $\kappa_{2V}$ in the determination of $\kappa_\lambda$.
In this context we do not impose the assumption that $\kappa_{2V}$ is the same for $V= W^\pm, Z$ but instead investigate the capabilities of $\mu$TRISTAN for simultaneous determinations of either $\kappa_\lambda$ and $\kappa_{2W}$ or $\kappa_\lambda$ and $\kappa_{2Z}$ making use of its different collider configurations. The importance of probing $\kappa_{2W}$ and $\kappa_{2Z}$ independently from each other is emphasised.

This paper is organised as follows: in \cref{sec:mutristan} we introduce the technical facets of the $\mu$TRISTAN experiment and comment on the currently explored physics reach of $\mu$TRISTAN 
regarding
Higgs physics. 
In \cref{sec:collider} we outline
the analysis methodology for our cut-and-count based signal-background discrimination that is used to obtain bounds on the relevant Higgs coupling modifiers and we present our results for the various processes under consideration for Higgs pair production. 
We present a summary and our conclusions in \cref{sec:conc}.

\section{The $\mu$TRISTAN 
collider}
\label{sec:mutristan}

There have been various proposals for future particle colliders in order to probe new physics beyond the SM.
Among them, muon colliders attract much attention since they have the potential to realise high centre-of-mass (COM) energies
and good precision simultaneously.
$\mu$TRISTAN is a proposal for an $e^-\mu^+$ or $\mu^+\mu^+$ collider 
based on ultra-slow muon technology~\cite{Aritome:2024rlu},
which has been developed for muon $g$-2/EDM experiments at J-PARC~\cite{Abe:2019thb}.
This technology creates ultra-slow muons from laser-ionised muonium, a $\mu^+e^-$ bound state, 
resulting in an anti-muon ($\mu^+$) beam with extremely low (normalised) emittance of 
$\mathcal{O}(1 \, \mu\mathrm{m})$~\cite{Aritome:2024rlu}.
Because this technology 
cannot be applied
for $\mu^-$,
it is not foreseen at $\mu$TRISTAN 
to implement a $\mu^-$ beam,
in contrast to conventional muon colliders. Instead, the two options for colliding beams pursued for $\mu$TRISTAN are $e^-\mu^+$ or $\mu^+\mu^+$ collisions.
Utilising a storage ring with 
a circumference of about $6-9$ km should enable the operation of a
$3$ TeV $\mu^+$ beam, which can be brought to collision with a $50$ GeV $e^-$ beam 
or another $3$ TeV $\mu^+$ beam.\footnote{This is called ``large-ring option" in Ref.~\cite{Hamada:2022mua}.}
The luminosity and the COM energy of the former and latter options were estimated to be 
$\mathcal{L}_{\mu^+ e^-}\simeq 4.6 \times 10^{33}\, \mathrm{cm}^{-2}\,\mathrm{s}^{-1}$, $E_{\mu^+ e^-}=775$ GeV and 
$\mathcal{L}_{\mu^+ \mu^+} \simeq 5.7 \times 10^{32} \, \mathrm{cm}^{-2}\, \mathrm{s}^{-1}$, $E_{\mu^+ \mu^+}=6$ TeV.
See Ref.~\cite{Hamada:2022mua} for more details.

In addition to the above ``reference'' design for $\mu$TRISTAN,
we also consider another option 
based on the CERN infrastructure, which would allow the use of the LHC/LEP tunnel of $27$ km circumference for the storage rings of the $e^-$ and $\mu^+$ beams,
resulting in a $100$ GeV $e^-$ beam and a $6.5$ TeV $\mu^+$ beam
(i.e., $\sqrt{s}\simeq 1.6$~TeV for $\mu^+e^-$ collisions and $\sqrt{s}= 13$ TeV for $\mu^+\mu^+$ collisions).
It should be noted that the $\mu^+$ beam with $6.5$ TeV loses its energy due to the synchrotron radiation by $1.1$ TeV per sec,
resulting in the dissipation time of the beam energy of
$\mathcal{O}(1\,\mathrm{sec})$, which is sufficiently long because the muons decay much earlier,
namely after $0.13$ sec under those conditions
(this decay time also determines the rate at which new $\mu^+$ beam bunches have to be injected to the storage ring~\cite{Hamada:2022mua}).

The physics programme at
the above collider options
will be quite different from conventional colliders. For instance, the $\mu^+e^-$ and $\mu^+\mu^+$ initial states imply that there are no tree-level $s$-channel processes within the SM.
Regarding single-Higgs production,
the most important
processes are WBF with $Z$-boson and $W$-boson exchange
in $\mu^+\mu^+$ and $\mu^+e^-$ collisions, respectively,
instead of Higgsstrahlung processes.
As shown in Refs.~\cite{Hamada:2022mua, Lu:2020dkx}, the reference design for the $\mu^+e^-$ collider with $(E_{\mu^+},E_{e^-})=(3\,\mathrm{TeV},50 \, \mathrm{GeV})$ enables 
the study of Higgs couplings ($\kappa_b$ and $\kappa_W$; the coupling modifiers are defined relative to the SM case, i.e.\ $\kappa_b = \kappa_W = 1$ in the SM at lowest order) with a precision at the percent or sub-percent level.
It should be noted that at the $\mu^+\mu^+$ collider, because 
of its high COM energy, the $\gamma/Z$-emitted $W$ boson fusion channel, $\mu^+ \mu^+ \to (\mu^+ \mu^+ \gamma/Z \to) \mu^+ W^+ \bar{\nu}_\mu h$, is also important for Higgs physics~\cite{Hamada:2024ojj}.
While this is a sub-leading process in the sense that its scattering amplitude contains one more coupling constant associated with the $\gamma/Z$ emission, its cross section is
proportional to the third power of the logarithm of the COM energy, $\left(\log s\right)^3$,
and hence can be significant. 
In fact, its cross section is $371\,\mathrm{fb}$ for $\sqrt{s}=10\, \mathrm{TeV}$ while that of the ``leading-order'' WBF process with $Z$-boson exchange
is $121~\mathrm{fb}$,
see Ref.~\cite{Hamada:2024ojj} for more details.
It should be noted that, as we shall see, this $\gamma/Z$-emitted WBF channel is of lesser importance in our study below compared to the single $h$ production. This is because we apply
a cut on the transverse momentum $p_T$ for the final state muon in the process, which chops off the contribution from the co-linear regime.
In addition, the Feynman diagrams for the di-higgs production yield a
different topology than
the single-$h$ case, leading to the different $\sqrt{s}$-dependence of the cross section.

These rich opportunities for collider phenomenology
motivate us to study di-Higgs production at $\mu$TRISTAN. While Ref.~\cite{Hamada:2022mua} states a precision for the Higgs triple coupling $\kappa_\lambda$ at the $\mathcal{O}(10-100)$\% level\footnote{This estimate was obtained in two ways:
the naive estimate of the statistical uncertainty in the di-higgs production, which gives $\mathcal{O}(10-100)\%$ precision,
and utilising the fact that the tri-linear coupling $\kappa_\lambda$ affects the single-$h$ production at the loop level~\cite{DiVita:2017vrr}, for which a precision of around $20\%$ was obtained.},
detailed studies are still missing.
We here take into account background processes and perform a simultaneous analysis for the determination of $\kappa_{2V}$ together with $\kappa_\lambda$,
as explained below.

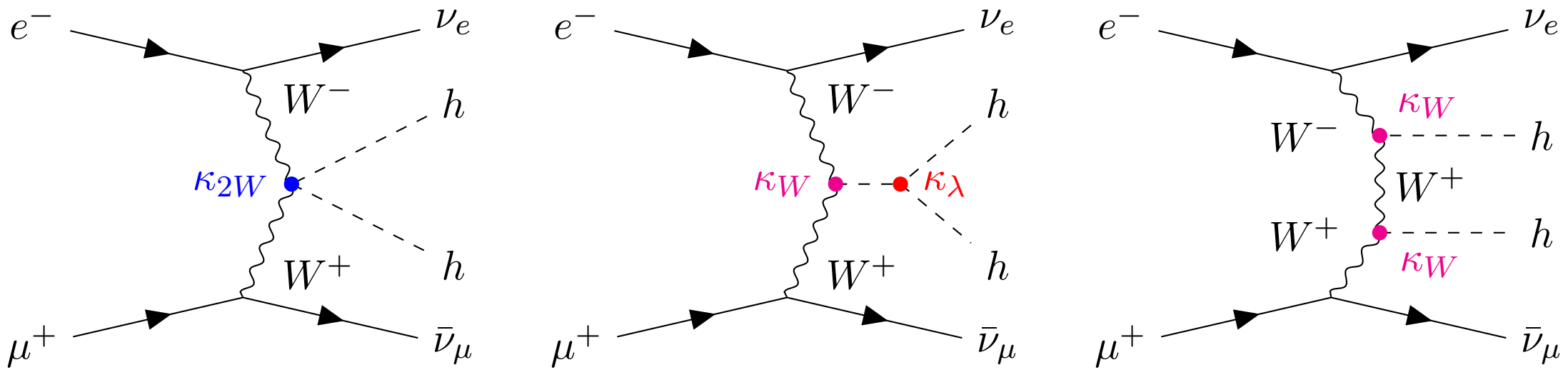
\begin{figure}[t]
\centering
\hfill
\begin{minipage}{0.32\textwidth}
\centering
\begin{tikzpicture}
\begin{feynman}
    \vertex (e1) at (-1.95, 1.5) {$\large e^-$};
    \vertex (mu2) at (-1.95, -1.5) {$\large \mu^+$};
    \vertex (a) at (0, 1.05);
    \vertex (b) at (0.,-1.05);
    \vertex (nu1) at (1.95, 1.5) {$\large \nu_e$};
    \vertex (nu2) at (1.95, -1.5) {$\large \bar \nu_\mu$};
    \vertex (c) at (0.45, 0);
    \vertex (h1) at (1.95, 0.75) {$\large h$};
    \vertex (h2) at (1.95, -0.75) {$\large h$};
    \diagram* {
        (e1) -- [fermion] (a) -- [fermion] (nu1),
        (mu2) -- [fermion] (b) -- [fermion] (nu2),
        (a) -- [boson, edge label=$\large W^-$] (c) -- [boson,edge label=$\large W^+$] (b),
        (h1) -- [scalar] (c) -- [scalar] (h2),
    };
    \fill[blue] (c) circle (2pt) node[left=2pt] {$\kappa_{2W}$};
\end{feynman}
\end{tikzpicture}
\end{minipage}\hfill\begin{minipage}{0.32\textwidth}
\centering
\begin{tikzpicture}
\begin{feynman}
    \vertex (e1) at (-1.95, 1.5) {$\large e^-$};
    \vertex (mu2) at (-1.95, -1.5) {$\large \mu^+$};
    \vertex (a) at (0, 1.05);
    \vertex (b) at (0.,-1.05);
    \vertex (nu1) at (1.95, 1.5) {$\large \nu_e$};
    \vertex (nu2) at (1.95, -1.5) {$\large \bar \nu_\mu$};
    \vertex (c) at (0.45, 0);
    \vertex (d) at (1.05, 0);
    \vertex (h1) at (1.95, 0.75) {$\large h$};
    \vertex (h2) at (1.95, -0.75) {$\large h$};
    \diagram* {
        (e1) -- [fermion] (a) -- [fermion] (nu1),
        (mu2) -- [fermion] (b) -- [fermion] (nu2),
        (a) -- [boson,edge label=$\large W^-$] (c) -- [boson,edge label=$\large W^+$] (b),
        (c) -- [scalar] (d),
        (h1) -- [scalar] (d) -- [scalar] (h2),
    };
    \fill[magenta] (c) circle (2pt) node[left=2pt] {$\kappa_{W}$};
    \fill[red] (d) circle (2pt) node[right=2pt] {$\kappa_{\lambda}$};
\end{feynman}
\end{tikzpicture}
\end{minipage}\hfill\begin{minipage}{0.32\textwidth}
\centering
\begin{tikzpicture}
\begin{feynman}
    \vertex (e1) at (-1.95, 1.5) {$\large e^-$};
    \vertex (mu2) at (-1.95, -1.5) {$\large \mu^+$};
    \vertex (a) at (0, 1.05);
    \vertex (b) at (0.,-1.05);
    \vertex (nu1) at (1.95, 1.5) {$\large \nu_e$};
    \vertex (nu2) at (1.95, -1.5) {$\large \bar \nu_\mu$};
    \vertex (c) at (0.45, 0.45);
    \vertex (d) at (0.45, -0.45);
    \vertex (h1) at (1.95, 0.45) {$\large h$};
    \vertex (h2) at (1.95, -0.45) {$\large h$};
    \diagram* {
        (e1) -- [fermion] (a) -- [fermion] (nu1),
        (mu2) -- [fermion] (b) -- [fermion] (nu2),
        (a) -- [boson,edge label'=$\large W^-$] (c) -- [boson,edge label=$\large W^+$] (d) -- [boson,edge label'=$\large W^+$] (b),
        (h1) -- [scalar] (c),
        (d) -- [scalar] (h2),
    };
    \fill[magenta] (c) circle (2pt) node[above right=1pt] {$\kappa_{W}$};
    \fill[magenta] (d) circle (2pt) node[below right=2pt] {$\kappa_{W}$};
\end{feynman}
\end{tikzpicture}
\end{minipage}

\caption{Representative Feynman diagrams
for Higgs pair production via $e^- \mu^+$ collisions.}
\label{fig:feyndiags}
\end{figure}

The primary processes of interest in the $\mu$TRISTAN environment are: 
\begin{enumerate}
    \item $e^- \mu^+ \to h h \nu_e \bar{\nu}_\mu$, proceeding via charged current $W^+ W^- \to h h $ scattering.
    \item $\mu^+ \mu^+ \to h h \mu^+ \mu^+$ 
    proceeding via neutral current $ZZ \to h h $ scattering. 
    \item $\mu^+ \mu^+ \to h h W^+ \mu^+ \bar{\nu}_\mu$ arising from $\gamma/Z$-induced $W^+ W^-$ fusion.
\end{enumerate}
Representative Feynman diagrams for these processes are shown in \cref{fig:feyndiags,fig:feyndiagssgmu,fig:feyndiagssgmuassociated}.
All the amplitudes receive contributions from diagrams containing the trilinear Higgs self-coupling modifier ($\kappa_\lambda$), the single-Higgs gauge-boson coupling modifier ($\kappa_W$ or $\kappa_Z$), and the quartic gauge-Higgs coupling modifier ($\kappa_{2W}$ or $\kappa_{2Z}$). The interference among these contributions is similar to WBF processes explored at
hadron~\cite{Figy:2008zd,Dreyer:2018qbw,ATLAS:2018rnh,ATLAS:2020jgy,ATLAS:2023qzf,CMS:2022cpr,ATLAS:2022xzm,CMS:2017hea,CMS:2017yfv,CMS:2022hgz,ATLAS:2015sxd,ATLAS:2021ifb,CMS:2020tkr} as well as lepton colliders~\cite{Chacko:2017xpd,DiVita:2017vrr, Li:2017daq, Abramowicz:2016zbo,Domenech:2022uud,Gonzalez-Lopez:2020lpd}, playing an essential role in shaping the cross-section behaviour.

\begin{figure}[!t]
\centering
\hfill
\begin{minipage}{0.32\textwidth}
\begin{tikzpicture}
\begin{feynman}
    \vertex (e1) at (-1.95, 1.5) {$\large \mu^+$};
    \vertex (mu2) at (-1.95, -1.5) {$\large \mu^+$};
    \vertex (a) at (0, 1.05);
    \vertex (b) at (0.,-1.05);
    \vertex (nu1) at (1.95, 1.5) {$\large \mu^+$};
    \vertex (nu2) at (1.95, -1.5) {$\large \mu^+$};
    \vertex (c) at (0.45, 0);
    \vertex (h1) at (1.95, 0.75) {$\large h$};
    \vertex (h2) at (1.95, -0.75) {$\large h$};
    \diagram* {
        (e1) -- [fermion] (a) -- [fermion] (nu1),
        (mu2) -- [fermion] (b) -- [fermion] (nu2),
        (a) -- [boson, edge label=$\large Z$] (c) -- [boson,edge label=$\large Z$] (b),
        (h1) -- [scalar] (c) -- [scalar] (h2),
    };
    \fill[blue] (c) circle (2pt) node[left=2pt] {$\kappa_{2Z}$};
\end{feynman}
\end{tikzpicture}
\end{minipage}\hfill\begin{minipage}{0.32\textwidth}
\centering
\begin{tikzpicture}
\begin{feynman}
    \vertex (e1) at (-1.95, 1.5) {$\large \mu^+$};
    \vertex (mu2) at (-1.95, -1.5) {$\large \mu^+$};
    \vertex (a) at (0, 1.05);
    \vertex (b) at (0.,-1.05);
    \vertex (nu1) at (1.95, 1.5) {$\large \mu^+$};
    \vertex (nu2) at (1.95, -1.5) {$\large \mu^+$};
    \vertex (c) at (0.45, 0);
    \vertex (d) at (1.05, 0);
    \vertex (h1) at (1.95, 0.75) {$\large h$};
    \vertex (h2) at (1.95, -0.75) {$\large h$};
    \diagram* {
        (e1) -- [fermion] (a) -- [fermion] (nu1),
        (mu2) -- [fermion] (b) -- [fermion] (nu2),
        (a) -- [boson,edge label=$\large Z$] (c) -- [boson,edge label=$\large Z$] (b),
        (c) -- [scalar] (d),
        (h1) -- [scalar] (d) -- [scalar] (h2),
    };
    \fill[magenta] (c) circle (2pt) node[left=2pt] {$\kappa_{Z}$};
    \fill[red] (d) circle (2pt) node[right=2pt] {$\kappa_{\lambda}$};
\end{feynman}
\end{tikzpicture}
\end{minipage}\hfill\begin{minipage}{0.32\textwidth}
\centering
\begin{tikzpicture}
\begin{feynman}
    \vertex (e1) at (-1.95, 1.5) {$\large \mu^+$};
    \vertex (mu2) at (-1.95, -1.5) {$\large \mu^+$};
    \vertex (a) at (0, 1.05);
    \vertex (b) at (0.,-1.05);
    \vertex (nu1) at (1.95, 1.5) {$\large \mu^+$};
    \vertex (nu2) at (1.95, -1.5) {$\large \mu^+$};
    \vertex (c) at (0.45, 0.45);
    \vertex (d) at (0.45, -0.45);
    \vertex (h1) at (1.95, 0.45) {$\large h$};
    \vertex (h2) at (1.95, -0.45) {$\large h$};
    \diagram* {
        (e1) -- [fermion] (a) -- [fermion] (nu1),
        (mu2) -- [fermion] (b) -- [fermion] (nu2),
        (a) -- [boson,edge label'=$\large Z$] (c) -- [boson,edge label=$\large Z$] (d) -- [boson,edge label'=$\large Z$] (b),
        (h1) -- [scalar] (c),
        (d) -- [scalar] (h2),
    };
    \fill[magenta] (c) circle (2pt) node[above right=1pt] {$\kappa_{Z}$};
    \fill[magenta] (d) circle (2pt) node[below right=2pt] {$\kappa_{Z}$};
\end{feynman}
\end{tikzpicture}
\end{minipage}
\caption{Representative Feynman diagrams
for Higgs pair production via $\mu^+ \mu^+$ collisions.}
\label{fig:feyndiagssgmu}
\end{figure}
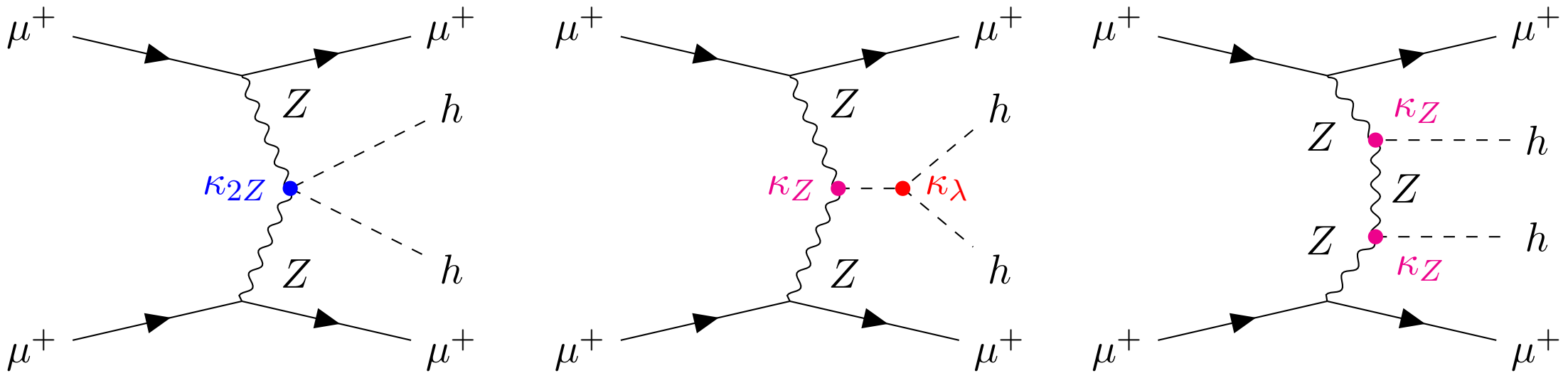
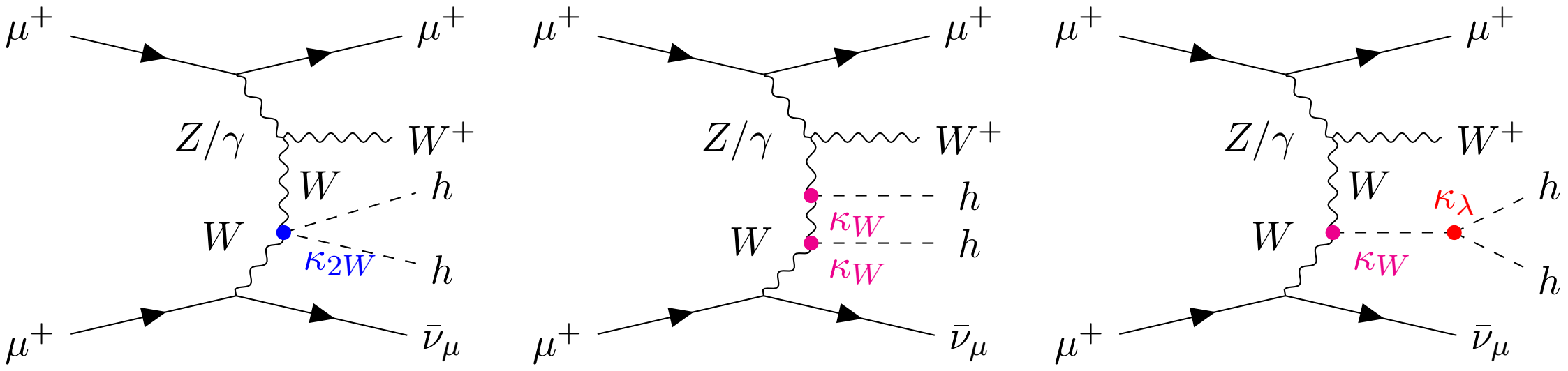
\begin{figure}[!t]
\centering
\hfill
\begin{minipage}{0.32\textwidth}
\centering
\begin{tikzpicture}
\begin{feynman}
    \vertex (e1) at (-1.95, 1.5) {$\large \mu^+$};
    \vertex (mu2) at (-1.95, -1.5) {$\large \mu^+$};
    \vertex (a) at (0, 1.05);
    \vertex (b) at (0.,-1.05);
    \vertex (nu1) at (1.95, 1.5) {$\large \mu^+$};
    \vertex (nu2) at (1.95, -1.5) {$\large \bar\nu_\mu$};
    \vertex (c) at (0.45, 0.45);
    \vertex (d) at (0.45, -0.45);
    \vertex (h1) at (1.95, 0.45) {$\large W^+$};\vertex (h2) at (1.95, -0.0) {$\large h$};
    \vertex (h3) at (1.95, -0.8) {$\large h$};
    \diagram* {
        (e1) -- [fermion] (a) -- [fermion] (nu1),
        (mu2) -- [fermion] (b) -- [fermion] (nu2),
        (a) -- [boson,edge label'=$\large Z/\gamma$] (c) -- [boson,edge label=$\large W$] (d) -- [boson,edge label'=$\large W$] (b),
        (h1) -- [boson] (c),
        (h3) -- [scalar] (d) -- [scalar] (h2),
    };
    \fill[blue] (d) circle (2pt) node[below right=2pt] {$\kappa_{2W}$};
\end{feynman}
\end{tikzpicture}
\end{minipage}\hfill\begin{minipage}{0.32\textwidth}
\centering
\begin{tikzpicture}
\begin{feynman}
    \vertex (e1) at (-1.95, 1.5) {$\large \mu^+$};
    \vertex (mu2) at (-1.95, -1.5) {$\large \mu^+$};
    \vertex (a) at (0, 1.05);
    \vertex (b) at (0.,-1.05);
    \vertex (nu1) at (1.95, 1.5) {$\large \mu^+$};
    \vertex (nu2) at (1.95, -1.5) {$\large \bar\nu_\mu$};
    \vertex (c) at (0.45, 0.45);
    \vertex (d) at (0.45, -0.1);
    \vertex (e) at (0.45, -0.55);
    \vertex (h1) at (1.95, 0.45) {$\large W^+$};
    \vertex (h2) at (1.95, -0.1) {$\large h$};
    \vertex (h3) at (1.95, -0.55) {$\large h$};
    \diagram* {
        (e1) -- [fermion] (a) -- [fermion] (nu1),
        (mu2) -- [fermion] (b) -- [fermion] (nu2),
        (a) -- [boson,edge label'=$\large Z/\gamma$] (c) -- [boson] (d) -- [boson] (e) -- [boson, edge label'=$\large W$](b),
        (h1) -- [boson] (c),
        (d) -- [scalar] (h2),
        (e) -- [scalar] (h3),
    };
    \fill[magenta] (e) circle (2pt) node[below right=1pt] {$\kappa_{W}$};
    \fill[magenta] (d) circle (2pt) node[below right=1pt] {$\kappa_{W}$};
\end{feynman}
\end{tikzpicture}
\end{minipage}\hfill\begin{minipage}{0.32\textwidth}
\centering
\begin{tikzpicture}
\begin{feynman}
    \vertex (e1) at (-1.95, 1.5) {$\large \mu^+$};
    \vertex (mu2) at (-1.95, -1.5) {$\large \mu^+$};
    \vertex (a) at (0, 1.05);
    \vertex (b) at (0.,-1.05);
    \vertex (nu1) at (1.95, 1.5) {$\large \mu^+$};
    \vertex (nu2) at (1.95, -1.5) {$\large \bar\nu_\mu$};
    \vertex (c) at (0.45, 0.45);
    \vertex (d) at (0.45, -0.45);
    \vertex (h1) at (1.95, 0.45) {$\large W^+$};
    \vertex (h2) at (1.6, -0.45);
    \vertex (h3) at (2.5, 0) {$\large h$};
    \vertex (h4) at (2.5, -0.9) {$\large h$};
    \diagram* {
        (e1) -- [fermion] (a) -- [fermion] (nu1),
        (mu2) -- [fermion] (b) -- [fermion] (nu2),
        (a) -- [boson,edge label'=$\large Z/\gamma$] (c) -- [boson,edge label=$\large W$] (d) -- [boson,edge label'=$\large W$] (b),
        (h1) -- [boson] (c),
        (d) -- [scalar] (h2),
        (h3) -- [scalar] (h2) -- [scalar] (h4),
    };
    \fill[red] (h2) circle (2pt) node[above=1pt] {$\kappa_{\lambda}$};
    \fill[magenta] (d) circle (2pt) node[below right=2pt] {$\kappa_{W}$};
\end{feynman}
\end{tikzpicture}
\end{minipage}
\caption{Representative Feynman diagrams
for Higgs pair production in association with a $W^+$ boson via $\mu^+ \mu^+$ collisions.}
\label{fig:feyndiagssgmuassociated}
\end{figure}
\begin{figure}[th]
    \centering
    \includegraphics[width=0.6\linewidth]{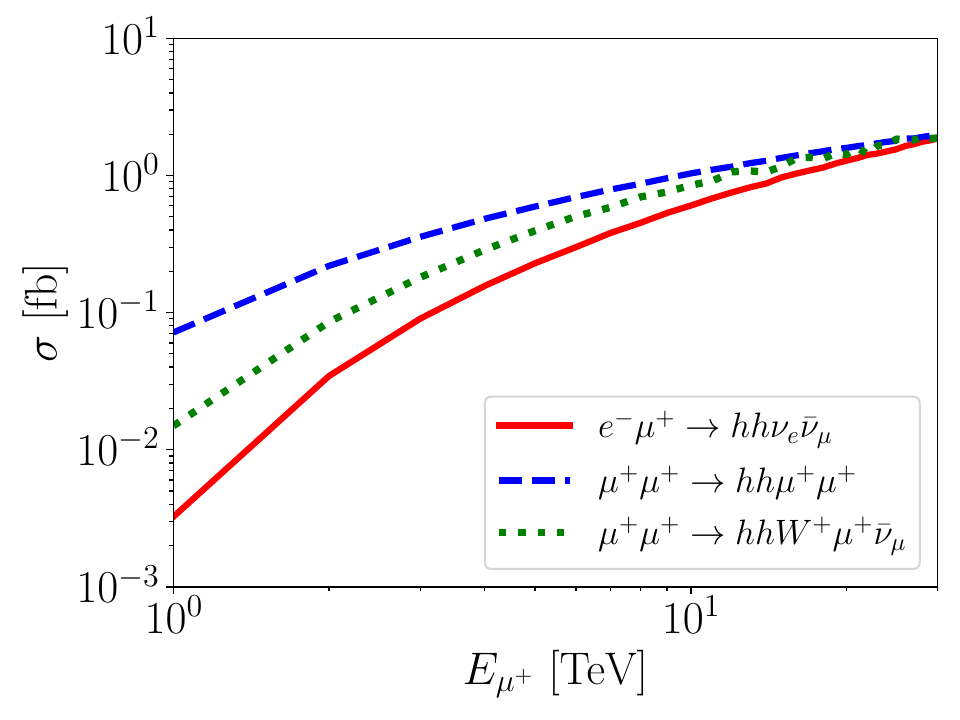}
    \caption{Cross-section predictions in the SM 
    as a function of the energy of the $\mu^+$ beam
    for the different processes that can potentially produce di-Higgs events at the $\mu$TRISTAN experiments as discussed in Refs.~\cite{Hamada:2022mua,Hamada:2024ojj}. 
     The energy of the $e^-$ beam for $e^- \mu^+$ collisions is fixed at 50~\text{GeV}, and the polarisations for the $e^-$ and the $\mu^+$ beams are set to $-70$\% and $+80$\%, respectively.\label{fig:crosssections}}
\end{figure}

In \cref{fig:crosssections}, the corresponding SM cross-sections (generated with \texttt{Madgraph5\_aMC@NLO}~\cite{Alwall:2014hca}) are displayed as a function of the energy of the $\mu^+$ beam for chosen polarisations. All channels exhibit a characteristic growth with increasing energy, reflecting the behaviour of longitudinal gauge boson scattering amplitudes. 

\section{Collider constraints}
\label{sec:collider}

\subsection{Relevance of independent probes of $\kappa_{2W}$ and $\kappa_{2Z}$}
\label{sec:kappa2V}

In analyses of Higgs pair production processes it is often assumed that the coupling of two Higgs bosons to two gauge bosons is governed by a universal coupling modifier $\kappa_{2V}$ with $\kappa_{2V} = \kappa_{2W} = \kappa_{2Z}$. However, custodial isospin-breaking effects can not only affect the relation between $\kappa_{V}$ and $\kappa_{2V}$, but can also give rise to phenomenologically viable scenarios with $\kappa_{2W} \neq \kappa_{2Z}$. It is therefore important to explore how well $\kappa_{2W}$ and  $\kappa_{2Z}$ can be experimentally determined without imposing the assumption $\kappa_{2W} = \kappa_{2Z}$.

In the SM, custodial symmetry ensures universal couplings between the Higgs and the gauge bosons. This relation, however, can be modified in extended scalar sectors, particularly for cases where the additional scalar fields transform non-trivially under $\text{SU}(2)_L$ and their vacuum expectation values (vevs) break custodial symmetry. These effects are especially relevant for models containing scalar triplets or higher-dimensional representations, where custodial symmetry can be broken at tree-level. Therefore, a difference between $\kappa_{2W}$ and $\kappa_{2Z}$ would be an experimental indication of such extended scalar sectors. 

Regarding possible realisations in concrete models, we first consider the widely explored Type-II Seesaw model, which extends the scalar sector by an additional complex $SU(2)_L$ triplet~\cite{Konetschny:1977bn,Mohapatra:1980yp,Lazarides:1980nt,Schechter:1980gr,Magg:1980ut,Cheng:1980qt}. The triplet vev ($v_\Delta$) modifies the tree-level relation between the gauge boson masses. The constraints from electroweak precision observables on the $\rho$ parameter, which at tree level is given
as $\rho \simeq 1 - 2 v_\Delta^2 / v^2$, where $v\simeq 246~\text{GeV}$ represents the total vev, 
restrict the triplet vev to
$v_\Delta \leq \mathcal{O}(1\,\text{GeV})$~\cite{Primulando:2019evb,Antusch:2018svb}. This limits the possible
deviations between $\kappa_{2W}$ and $\kappa_{2Z}$ at tree-level, which for this class of models are therefore not expected to lead to a sizeable splitting
between the two modifiers within the phenomenologically allowed parameter space. 
The situation can be different
in the extended Georgi-Machacek model~\cite{Keeshan:2018ypw,Chen:2025vtg}, where custodial symmetry is not directly imposed on the scalar potential. In this case relatively large deviations between $\kappa_{2W}$ and $\kappa_{2Z}$ are possible in the phenomenologically viable region of the parameter space, for instance scenarios where simultaneously $\kappa_{2W}$ is shifted upward from the SM value of $\kappa_{2V} = 1$ by about 30\% and $\kappa_{2Z}$ is shifted downward by about 10\%~\cite{deanprivatecommunication}.
An experimental determination of $\kappa_{2W}$ and $\kappa_{2Z}$ that can resolve possible deviations at the 10\% level or better would therefore be desirable.

\subsection{Event simulation and fiducial selection}
\label{sec:events}
Events for the processes of interest are generated with \texttt{Madgraph5\_aMC@NLO}~\cite{Alwall:2014hca}. The coupling modifiers $\kappa_{2W}$, $\kappa_{2Z}$ and $\kappa_\lambda$ are varied directly at the level of the matrix elements through the \texttt{Helas} routines~\cite{Murayama:1992gi}.
\subsubsection{Higgs pair production in $e^- \mu^+$ collisions}
\begin{figure}[!t]
    \centering
    \includegraphics[width=0.48\linewidth]{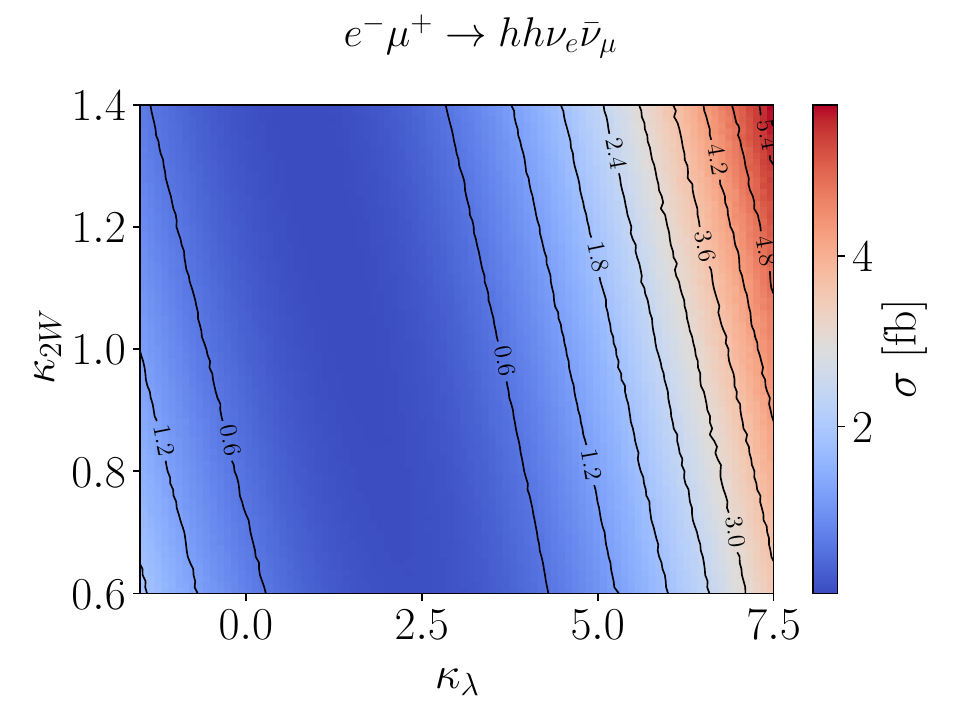}
    \includegraphics[width=0.48\linewidth]{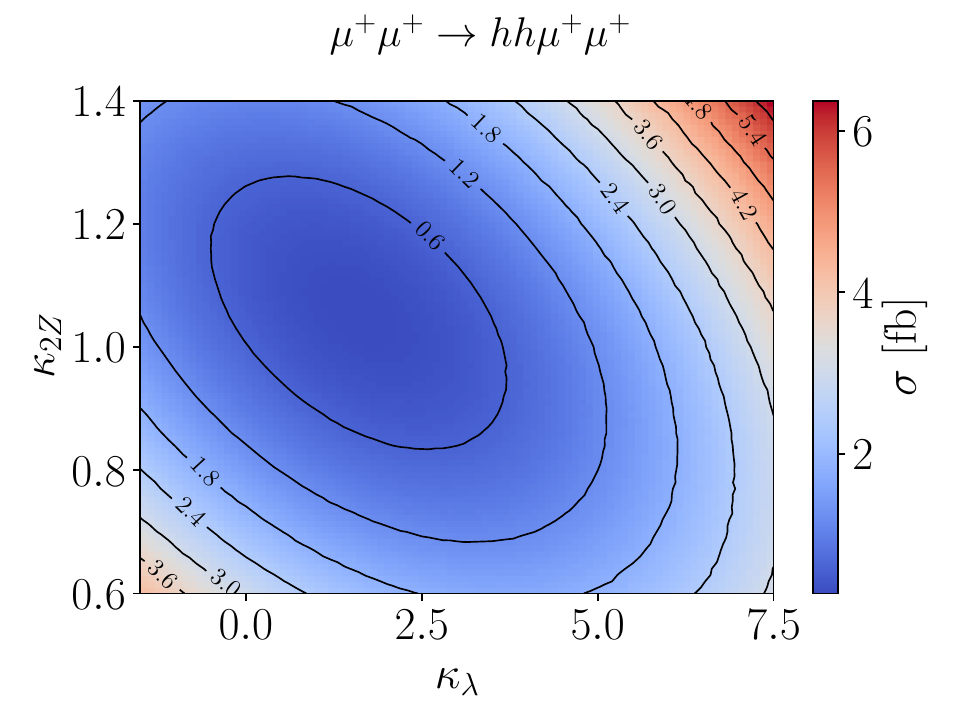}
    \caption{Dependence of the cross-sections for
    the processes \textbf{(left)} $e^-\mu^+ \to h h \nu_e \bar\nu_\mu$ and \textbf{(right)} $\mu^+ \mu^+ \to h h \mu^+ \mu^+$ 
    on the coupling modifiers 
    $\kappa_\lambda$, $\kappa_{2W}$ and  
    $\kappa_\lambda$, $\kappa_{2Z}$, respectively. The energies for the colliding electron and muon beams are set to 50~GeV and 3~TeV, respectively. The beam polarisation of the $e^-$ beam is $-70\%$, while for the $\mu^+$ beam it is $+80\%$. \label{fig:xsec_scaling}}
\end{figure}

The primary process of interest for this initial state proceeds via $WW$-fusion, producing a pair of Higgs bosons in a manner analogous to that at high-energy $e^- e^+ / \mu^- \mu^+$colliders. For the $e^- \mu^+$ initial state
the absence of Higgstrahlung contributions leads to a  clearly defined final-state topology. As in other leptonic collider environments, the fully hadronic decay of the two produced Higgs bosons into $b \bar b$ pairs constitutes a particularly attractive channel, owing to the absence of QCD backgrounds associated with hadronic initial states. 
Therefore a particularly important channel is
\begin{equation}
e^- \mu^+ \to h h \nu_e \bar{\nu}_\mu \to b \bar b b \bar b \nu_e \bar{\nu}_\mu .
\end{equation}
The dependence of the Higgs pair production cross-section 
on $\kappa_{2W}$ and $\kappa_{\lambda}$ is shown in the left plot of \cref{fig:xsec_scaling}. Since the COM energy of 775~GeV yields only a moderate suppression of the Higgs propagator contribution in the diagram depending on $\kappa_{\lambda}$, see the middle diagram in \cref{fig:feyndiags}, the cross-section shows a dependence on $\kappa_{\lambda}$ that is more pronounced than the variation along the $\kappa_{2W}$ direction displayed in Fig.~\ref{fig:xsec_scaling}.
This behaviour can also be understood from the $\kappa$-scaling of the $W h \to W h $ polarised amplitudes (considering the effective-$W$ approximation~\cite{Dawson:1984gx,Contino:2010mh}) for $\sqrt{s} \gg M_W+m_h$~\cite{Englert:2023uug},
\begin{equation}
    \frac{M_W^2}{s}\mathcal{A} (W_L h \to W_L h) \sim \frac{M_W}{\sqrt{s}} \mathcal{A} (W_T h \to W_T h) \sim \kappa_{2W} - \kappa^2_{W} + \kappa_W \kappa_\lambda\frac{3 m_h^2}{s},
    \label{eqn:xsec_scaling}
\end{equation}
where $s$ is the effective COM energy
and $W_{L(T)}$ is the longitudinal (transverse) components of the $W$ boson.
The $\kappa_{\lambda}$-dependent contribution is seen to be suppressed with an inverse power of $s$ compared to the other contributions in the high-energy limit.
While $\kappa_{\lambda}$ and $\kappa_{2W}$ are varied over the experimentally allowed range in Fig.~\ref{fig:xsec_scaling}, $\kappa_{W}$ is confined to be close to 1 by the results from the single Higgs production processes at the LHC~\cite{ATLAS:2022vkf,ATLAS:2026pdi,CMS:2026zxu} 
(constraints on $\kappa_V$ from a fit to electroweak precision observables have recently been investigated in Ref.~\cite{Fischer:2026bka}).

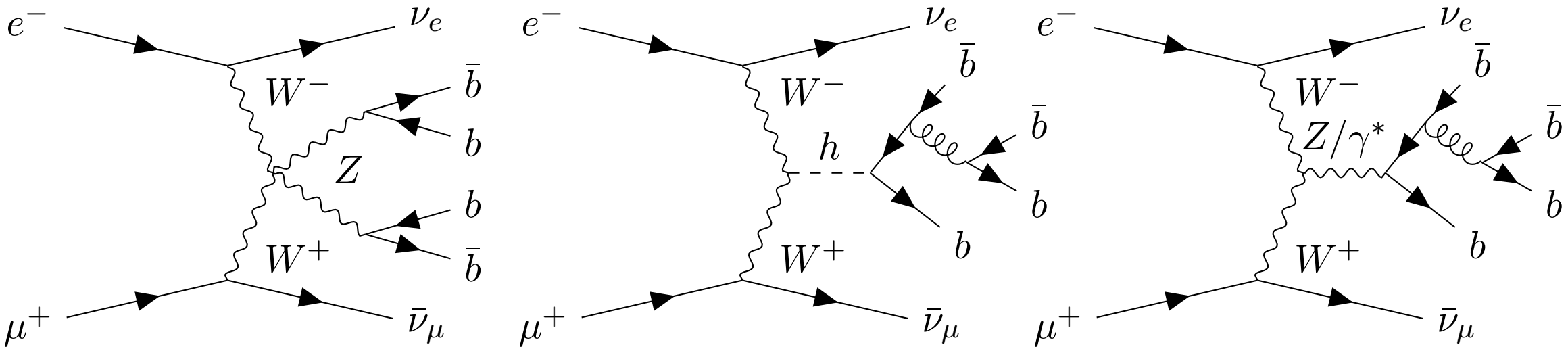
\begin{figure}[!t]
\centering
\hfill
\begin{minipage}{0.32\textwidth}
\centering
\begin{tikzpicture}
\begin{feynman}
    \vertex (e1) at (-1.95, 1.5) {$\large e^-$};
    \vertex (mu2) at (-1.95, -1.5) {$\large \mu^+$};
    \vertex (a) at (0, 1.05);
    \vertex (b) at (0.,-1.05);
    \vertex (nu1) at (1.95, 1.5) {$\large \nu_e$};
    \vertex (nu2) at (1.95, -1.5) {$\large \bar \nu_\mu$};
    \vertex (c) at (0.45, 0);
    \vertex (h1) at (1.35, 0.6);
    \vertex (h2) at (1.35, -0.6);
    \vertex (b1) at (2.4, 0.3) {$\Large b$};
    \vertex (b2) at (2.4, 0.9) {$\Large \bar b$};
    \vertex (b3) at (2.4, -0.3) {$\Large b$};
    \vertex (b4) at (2.4, -0.9) {$\Large \bar b$};
    \diagram* {
        (e1) -- [fermion] (a) -- [fermion] (nu1),
        (mu2) -- [fermion] (b) -- [fermion] (nu2),
        (a) -- [boson, edge label=$\large W^-$] (c) -- [boson,edge label=$\large W^+$] (b),
        (h1) -- [boson, edge label=$\large Z$] (c) -- [boson] (h2),
        (b1) -- [fermion] (h1) -- [fermion] (b2),
        (b3) -- [fermion] (h2) -- [fermion] (b4),
    };
\end{feynman}
\end{tikzpicture}
\end{minipage}\hfill\begin{minipage}{0.32\textwidth}
\centering
\begin{tikzpicture}
\begin{feynman}
    \vertex (e1) at (-1.95, 1.5) {$\large e^-$};
    \vertex (mu2) at (-1.95, -1.5) {$\large \mu^+$};
    \vertex (a) at (0, 1.05);
    \vertex (b) at (0.,-1.05);
    \vertex (nu1) at (1.95, 1.5) {$\large \nu_e$};
    \vertex (nu2) at (1.95, -1.5) {$\large \bar \nu_\mu$};
    \vertex (c) at (0.45, 0);
    \vertex (d) at (1.25, 0);
    \vertex (h1) at (1.65, 0.5) ;
    \vertex (h3) at (2.2, 1.1) {$\large \bar b$};
    \vertex (h2) at (2.15, -0.7) {$\large b$};
    \vertex (g1) at (2.2, 0.1);
    \vertex (b1) at (2.9, 0.5) {$\large \bar b$};
    \vertex (b2) at (2.9, -0.3) {$\large b$};
    \diagram* {
        (e1) -- [fermion] (a) -- [fermion] (nu1),
        (mu2) -- [fermion] (b) -- [fermion] (nu2),
        (a) -- [boson,edge label=$\large W^-$] (c) -- [boson,edge label=$\large W^+$] (b),
        (c) -- [scalar, edge label=$\large h$] (d),
        (h3) -- [fermion] (h1) -- [fermion] (d) -- [fermion] (h2),
        (h1) -- [gluon] (g1),
        (b1) -- [fermion] (g1) -- [fermion] (b2)
    };
\end{feynman}
\end{tikzpicture}
\end{minipage}\hfill\begin{minipage}{0.32\textwidth}
\centering
\begin{tikzpicture}
\begin{feynman}
    \vertex (e1) at (-1.95, 1.5) {$\large e^-$};
    \vertex (mu2) at (-1.95, -1.5) {$\large \mu^+$};
    \vertex (a) at (0, 1.05);
    \vertex (b) at (0.,-1.05);
    \vertex (nu1) at (1.95, 1.5) {$\large \nu_e$};
    \vertex (nu2) at (1.95, -1.5) {$\large \bar \nu_\mu$};
    \vertex (c) at (0.45, 0);
    \vertex (d) at (1.25, 0);
    \vertex (h1) at (1.65, 0.5) ;
    \vertex (h3) at (2.2, 1.1) {$\large \bar b$};
    \vertex (h2) at (2.15, -0.7) {$\large b$};
    \vertex (g1) at (2.2, 0.1);
    \vertex (b1) at (2.9, 0.5) {$\large \bar b$};
    \vertex (b2) at (2.9, -0.3) {$\large b$};
    \diagram* {
        (e1) -- [fermion] (a) -- [fermion] (nu1),
        (mu2) -- [fermion] (b) -- [fermion] (nu2),
        (a) -- [boson,edge label=$\large W^-$] (c) -- [boson,edge label=$\large W^+$] (b),
        (c) -- [boson,edge label=$\large Z/\gamma^*$] (d),
        (h3) -- [fermion] (h1) -- [fermion] (d) -- [fermion] (h2),
        (h1) -- [gluon] (g1),
        (b1) -- [fermion] (g1) -- [fermion] (b2)
    };
\end{feynman}
\end{tikzpicture}
\end{minipage}

\caption{Representative Feynman diagrams
for example background processes to Higgs pair production 
in $e^- \mu^+$ collisions.}
\label{fig:feyndiagsbg}
\end{figure}

The resulting backgrounds for the final state where both Higgs bosons decay into a $b\bar b$ pair arise primarily from two sources. The first contribution originates from vector-boson scattering processes producing four $b$ quarks in the final state ($\mathcal{O}(\alpha_{\text{EM}}^6)$).
The second is $b\bar b \nu_e \bar{\nu}_\mu$ production via intermediate $h/Z/\gamma^*$ states, followed by a radiative QCD emission from one of the $b$ quarks that subsequently splits into a $b\bar b$ pair ($\mathcal{O}(\alpha_s^2 \alpha_{\text{EM}}^4)$).
Representative Feynman diagrams
for the signal and background processes are shown in~\cref{fig:feyndiags,fig:feyndiagsbg}.

Events for both the signal and background processes (for $E_{e^-} = 50~\text{GeV},~E_{\mu^+} = 3~\text{TeV}$) have been generated in our analysis with the following generator-level cuts: $p_T^b > 20~\text{GeV}$ to select energetic $b$ quarks arising from Higgs decays, and $E_T^{\text{miss.}} > 20~\text{GeV}$ to account for the neutrinos in the final state. At the analysis level, the \texttt{pylhe}~\cite{PuckNeuwirth:2026nco} package interfaced with \texttt{Scikit-HEP}~\cite{Rodrigues:2020syo} is used to read the corresponding LHE output files and apply the analysis cuts. 

\begin{figure}[!t]
    \centering
    \includegraphics[width=0.48\linewidth]{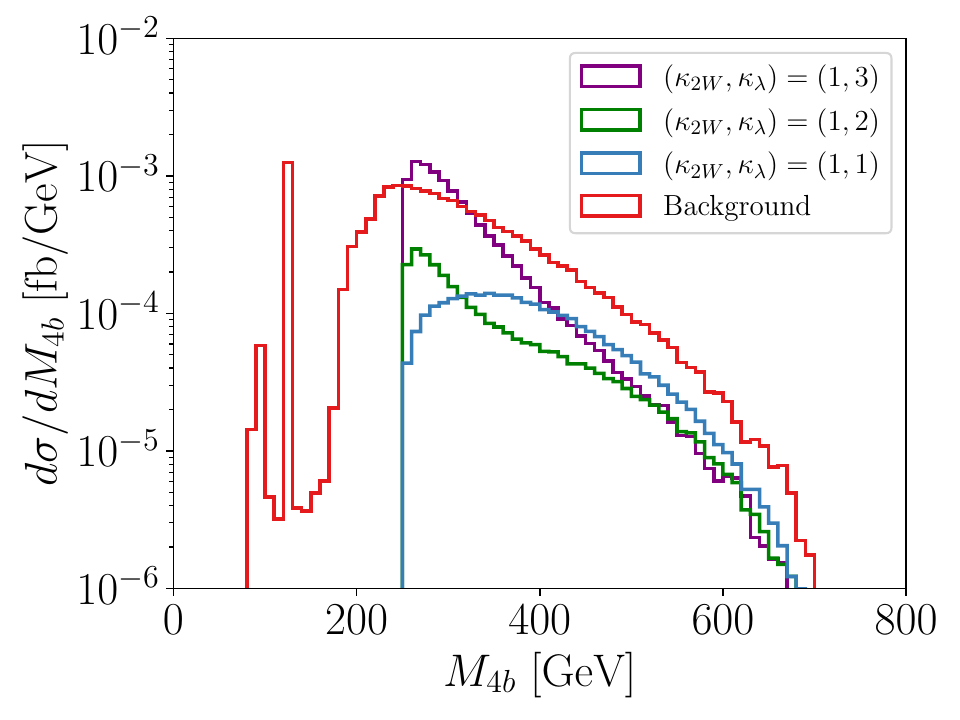}
    \includegraphics[width=0.48\linewidth]{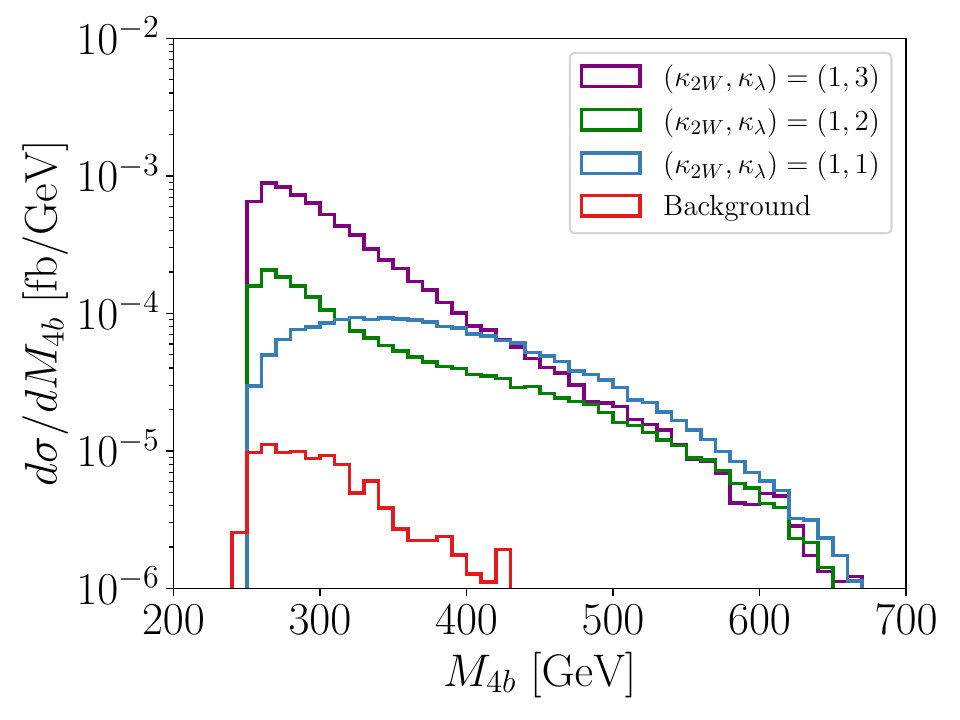}
    \caption{The four $b$-jet invariant mass $M_{4b}$ for the signal (for $\kappa_{2W} = 1$ and $\kappa_\lambda=1,~2,~3$) and background events \textbf{(left)} before analysis cuts and \textbf{(right)} after cuts. 
    }
    \label{fig:mhhdistemu}
\end{figure}

For the final state under consideration, we require at least four $b$-jets, each satisfying $p_T^b > 25~\text{GeV}$. In addition, a missing transverse energy requirement of $E_T^{\text{miss.}} > 40~\text{GeV}$ is imposed. The four $b$ quarks are then used to reconstruct the four $b$-quark invariant mass ($M_{4b}$). The corresponding distributions for the various processes are shown in Fig.~\ref{fig:mhhdistemu}. Furthermore, we require $M_{4b}$ to satisfy $M_{4b} > 200~\text{GeV}$. To further minimise the backgrounds resulting from the $ZZ$ final state (\textit{cf.} Fig.~\ref{fig:mhhdistemu}), we 
determine the best pairing among the final state $b$-jets by minimising the quantity
\begin{equation*}
    (m_{b_1 b_2}- 125 \, \mathrm{GeV})^2+(m_{b_3b_4}-125 \, \mathrm{GeV})^2,
\end{equation*}
which suggests that $b_{1,2}$ forms the first Higgs boson, and $b_{3,4}$ forms the second Higgs boson. We then require the invariant mass cut $120~\text{GeV} \leq m_{b_1,b_2},~m_{b_3,b_4} \leq 130~\text{GeV}$. The resulting cross sections of both signal (in particular, for $\kappa_{2W,\lambda}=1$) and background processes, after the full set of cuts are presented in \cref{tab:emu_sg_bg}.

\begin{table}[!htpb]
    \centering
    \begin{tabular}{|c|c|c|c|c|}
    \hline
        Process & \texttt{MadGraph} Command & $\sigma$~[fb] &  $A$ & $\sigma\times A$~[fb]\\
        \hline
        
        Signal & \texttt{e- mu+ > h h ve vm\mytexttilde, h > b b\mytexttilde} &  0.043 & 0.81 & 0.0348\\
        Background & \texttt{e- mu+ > b b\mytexttilde~b b\mytexttilde~ve vm\mytexttilde~QCD=2 QED=6} & 0.28 & 0.006 & 0.0018\\
        \hline
    \end{tabular}
    \caption{The signal (for $\kappa_{2W,\lambda}=1$) and the background processes for di-Higgs production 
    in $e^- \mu^+$ collisions, the relevant commands used within \texttt{Madgraph5} for event generation, their cross-sections, acceptances ($A$) after kinematic cuts, and the final cross-section after cuts.}
    \label{tab:emu_sg_bg}
\end{table}
The total numbers of signal ($N_S$) and background events ($N_B$) are then given by
\begin{equation}
    \begin{split}
        N_S &= L_{\text{int.}} \times \sigma_S \times A_S \,, \\
        N_B &= L_{\text{int.}} \times \sum_{i\in \text{bgs.}} \sigma_B^i \times A_B^i \,.
    \end{split}
    \label{eq:numevents}
\end{equation}
Here $L_\text{int.}$ represents the integrated luminosity, $\sigma_S$ is the signal cross-section, $\sigma_B^i$ is the background cross-section for background $i$, and $A_{S,B}$ are the respective acceptances.
The corresponding statistical significance is evaluated as
\begin{equation}
    \mathcal{S} = \frac{N_S}{\sqrt{N_S + N_B}} \, .
\end{equation}
Including a systematic uncertainty $\varepsilon$, the uncertainty in the number of signal (background) events is taken to be
\begin{equation}
    \delta N_{S,B} = \varepsilon \times N_{S,B} \, .
\end{equation}
The statistical significance in the presence of systematic uncertainties is then given by
\begin{equation}
    \mathcal{S}_{\text{syst.}} = \frac{N_S}{\sqrt{N_S + N_B + \delta N_S^2 + \delta N_B^2}} \, .
    \label{eq:senssyst}
\end{equation}

As a first check, the statistical significance of the di-Higgs signal arising from the SM ($\kappa_{2W,\lambda}=1$) is evaluated over the corresponding backgrounds. With this cut-and-count analysis, at an integrated luminosity of $1~\text{ab}^{-1} \text{ in }10~\text{years}$, 
the SM signal can be observed with a statistical significance of $\mathcal{S} \sim 
5.8\sigma$ over the background-only hypothesis, and $\mathcal{S}_{\text{syst.}} \sim 
5.0\sigma$ for the case where a systematic uncertainty of $\varepsilon = 10\%$ is included. With improved analysis techniques, such as machine-learning based classifiers, one can expect further improvements in the quoted statistical significances. Thus, we expect that an SM signal of Higgs pair production should be observable at $\mu$TRISTAN with $e^- \mu^+$ collisions.

\begin{figure}[th]
    \centering
    \includegraphics[width=0.48\linewidth]{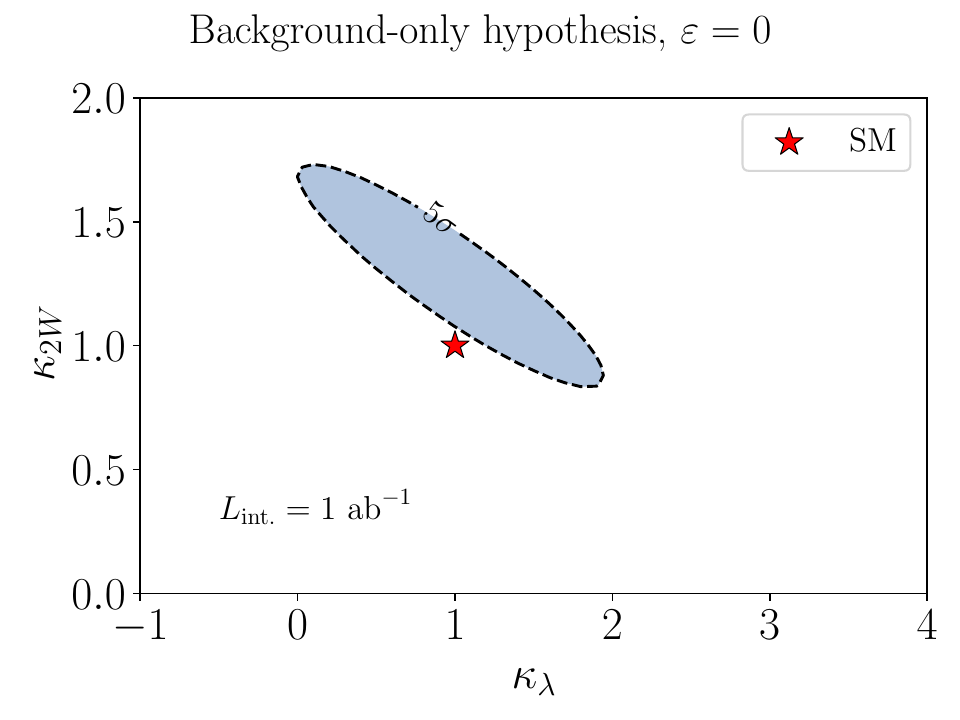}
    \includegraphics[width=0.48\linewidth]{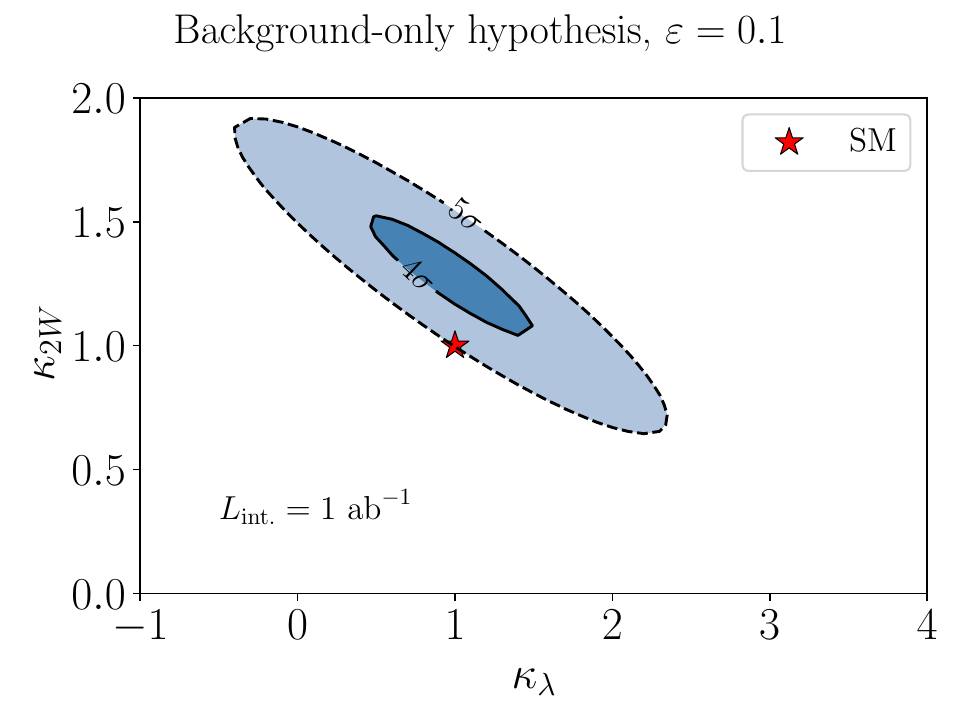}
    \caption{Constraints on the $\kappa_{2W}, \kappa_\lambda$ parameter space from the process $e^-\mu^+ \to h h \nu_e\bar\nu_\mu \to b \bar b b \bar b \nu_e\bar\nu_\mu$ 
    for values of the systematic uncertainty of $\varepsilon = 0$ \textbf{(left)} and $\varepsilon = 0.1$ \textbf{(right)}.
    The contours represent the statistical significance over the background-only hypothesis. The $e^-$ and $\mu^+$ beams have energies of 50~GeV and 3~TeV, respectively, and polarisations of
    $-70$\% and $+80$\%, respectively. \label{fig:mutristan_bg_only}}
\end{figure}

\begin{figure}[th]
    \centering
    \includegraphics[width=0.48\linewidth]{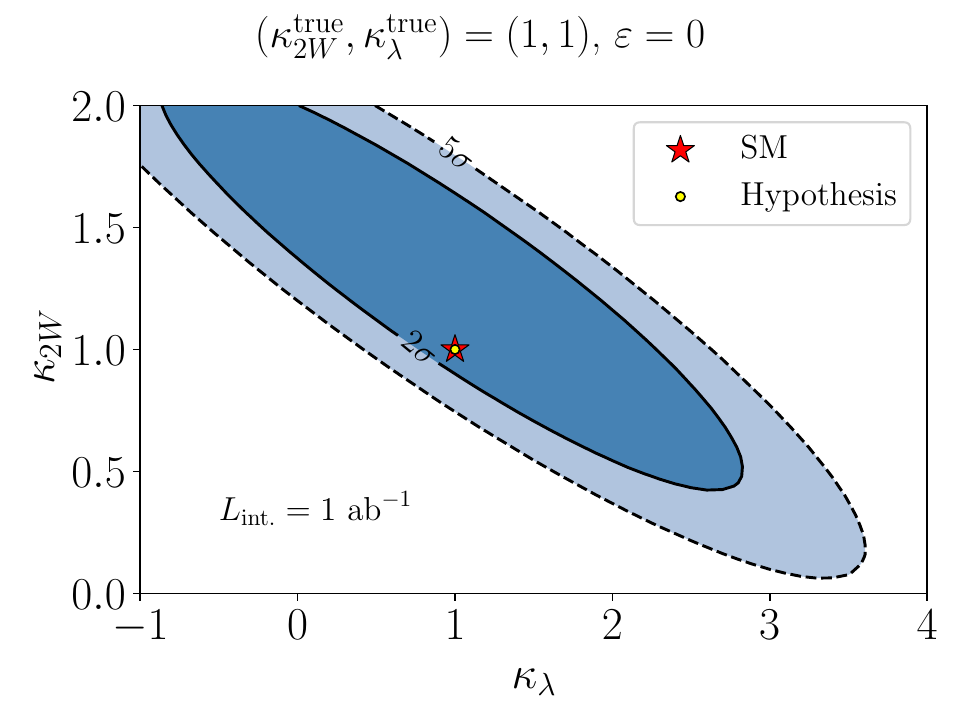}
    \includegraphics[width=0.48\linewidth]{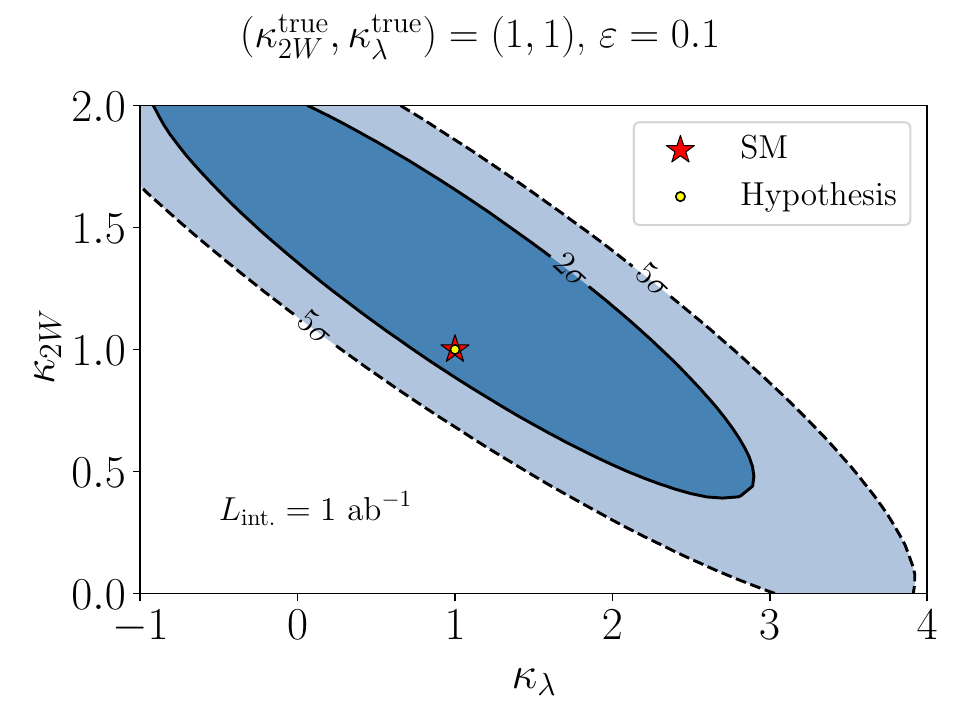}
    \caption{Constraints on the $\kappa_{2W},~\kappa_\lambda$ parameter space from the process $e^- \mu^+ \to h h \nu_e\bar\nu_\mu \to b \bar b b \bar b \nu_e\bar\nu_\mu$ for values of the systematic uncertainty of $\varepsilon = 0$ \textbf{(left)} and $\varepsilon = 0.1$ \textbf{(right)}. The contours represent the statistical significance over the background including the SM-like signal assuming that $\kappa_\lambda=1$, $\kappa_{2W} = 1$ is realised in Nature. The $e^-$ and $\mu^+$ beams have energies of 50~GeV and 3~TeV, respectively, and polarisations of
    $-70$\% and $+80$\%, respectively. 
    \label{fig:mutristan_sg_kl_1}}
\end{figure}

\begin{figure}[th]
    \centering
    \includegraphics[width=0.48\linewidth]{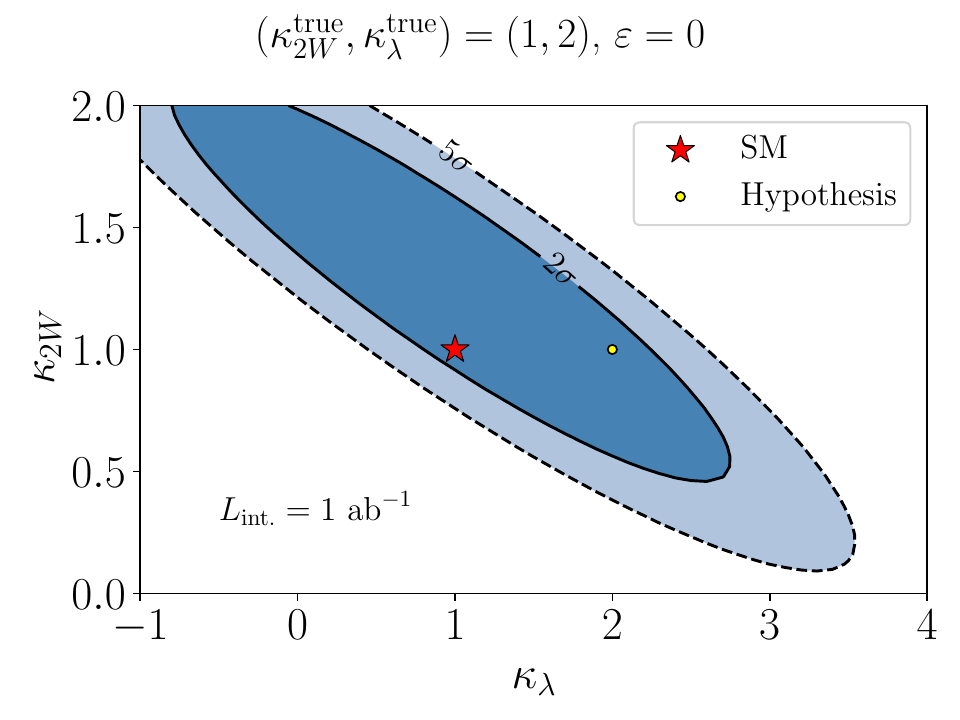}
    \includegraphics[width=0.48\linewidth]{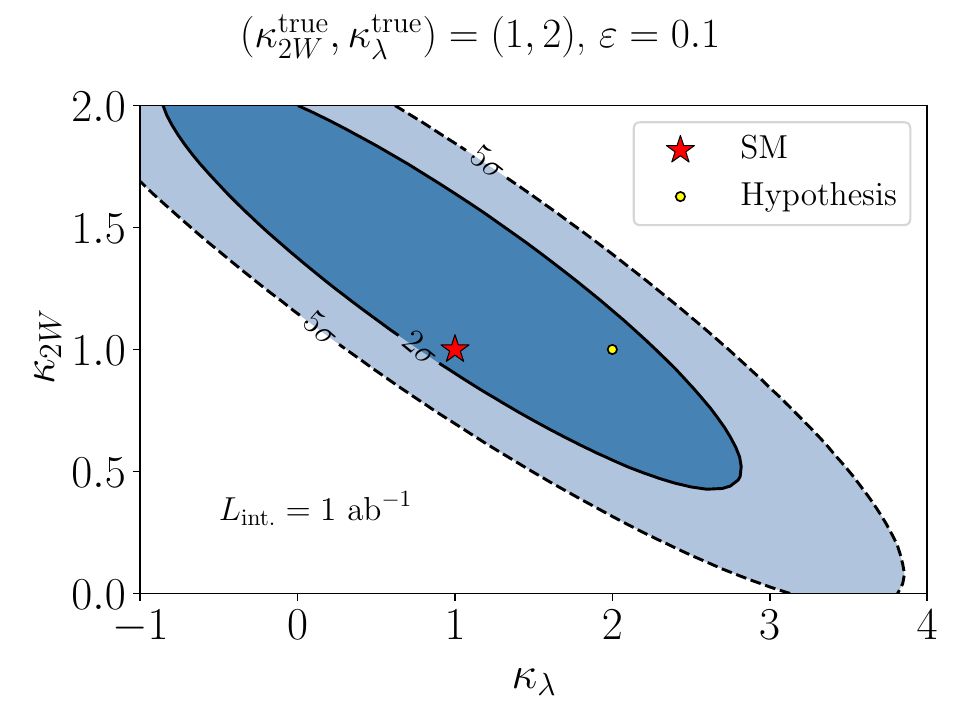}
    \caption{Constraints on the $\kappa_{2W},~\kappa_\lambda$ parameter space from the process $e^- \mu^+ \to h h \nu_e\bar\nu_\mu \to b \bar b b \bar b \nu_e\bar\nu_\mu$ for values of the systematic uncertainty of $\varepsilon = 0$ \textbf{(left)} and $\varepsilon = 0.1$ \textbf{(right)}. The contours represent the statistical significance over the background including the signal assuming that $\kappa_\lambda=2$, $\kappa_{2W} = 1$ is realised in Nature. The $e^-$ and $\mu^+$ beams have energies of 50~GeV and 3~TeV, respectively, and polarisations of
    $-70$\% and $+80$\%, respectively.  
    \label{fig:mutristan_sg_kl_2}}
\end{figure}

We now proceed to evaluate the sensitivities to the coupling modifiers $\kappa_{2W}$ and $\kappa_{\lambda}$ in three distinct scenarios (for an integrated luminosity of $L_{\text{int.}}=1~\text{ab}^{-1}$):
\begin{enumerate}
    \item Statistical sensitivity over the background-only hypothesis. The corresponding contours (for $\varepsilon = 0$ and $\varepsilon = 0.1$) are shown in \cref{fig:mutristan_bg_only}. Note that, for $\varepsilon=0$ ($\varepsilon=0.1$), throughout the entire ($\kappa_{2W},\kappa_\lambda$) parameter space, we always get a statistical significance greater than $4\sigma~(3\sigma)$.
    
    \item The di-Higgs production process with $\kappa_{2W} = 1$ and $\kappa_{\lambda} = 1$ is included together with the backgrounds, corresponding to the assumption that $\kappa_{2W,\lambda} = 1$ is realised in Nature. The resulting $2\sigma$ and $5\sigma$ contours (for $\varepsilon = 0$ and $\varepsilon = 0.1$) are shown in \cref{fig:mutristan_sg_kl_1}.
    
    \item The di-Higgs production process with $\kappa_{2W} = 1$ and $\kappa_{\lambda} = 2$ is included together with the backgrounds, corresponding to the scenario in which $\kappa_{2W} = 1$ and $\kappa_{\lambda} = 2$ are realised in Nature. The corresponding $2\sigma$ and $5\sigma$ contours (for $\varepsilon = 0$ and $\varepsilon = 0.1$) are shown in \cref{fig:mutristan_sg_kl_2}.
\end{enumerate}


At this point, a few comments are in order: as one can see, the exclusion contours follow the cross-section 
behaviour with the coupling modifiers (\emph{c.f.}~\cref{fig:xsec_scaling}). 
Therefore even with improvements in analysis techniques or a reduction of the uncertainties the resulting exclusion contours would have similar shapes (see also \cref{fig:mutristan_improve_comb} below). As explained above, the COM energy of the considered $e^-\mu^+$ initial state yields a significant sensitivity to $\kappa_\lambda$.
While the expected bounds on $\kappa_{2W}$ in this $\mu$TRISTAN collider configuration are significantly weaker than the latest bounds from the LHC on $\kappa_{2V}$~\cite{CMS:2026nuu}, the expected bounds on $\kappa_{\lambda}$ are significantly stronger ($\lesssim O(1)$) than the current LHC bounds~\cite{CMS:2026nuu}. The LHC bounds on $\kappa_\lambda$ will further improve at the HL-LHC, where
with an integrated luminosity of $3~\text{ab}^{-1}$ one expects $O(30\%)$ bounds on $\kappa_\lambda$ at 68\% CL under the assumption that $\kappa_{tt} = 0$~\cite{ATLAS:2025eii}. On the other hand, at the considered $\mu$TRISTAN collider configuration the $1\sigma$ bounds on 
$\kappa_\lambda$ are for the case of the SM hypothesis, i.e.\ assuming that $\kappa_\lambda = 1$ and $\kappa_{2V} = 1$ are realised in Nature (assuming $\varepsilon=0.1$, for a fixed value of $\kappa_{2V}=1$),
\begin{equation}
    \kappa_\lambda \in [0.9,1.7],
\end{equation}
which holds independently of the value of $\kappa_{tt}$.

As a final step of this part of our analysis we investigate whether improvements in the collider configurations could improve the obtained sensitivity, for example by increasing the energy of the electron/muon beams or improving the instantaneous luminosity to obtain a greater integrated luminosity with the same run-time. 
In particular, we consider scenarios with an increased energy of the electron beam (motivated by the fact that one can accelerate electrons to $O(100~\text{GeV})$ in the existing tunnel at CERN), an increased energy of the muon beam to $\sim 6.5~\text{TeV}$, an increased integrated luminosity of $3~\text{ab}^{-1}$, and a combination of all three. The resulting contours are shown in \cref{fig:mutristan_improve_comb}. 
One can observe a significant
improvement in the bounds on $\kappa_{2W}$ resulting from the increase in the COM energy, while only a 
moderate improvement is obtained in the bounds on $\kappa_\lambda$.

\begin{figure}[htb]
    \centering
    \includegraphics[width=0.49\linewidth]{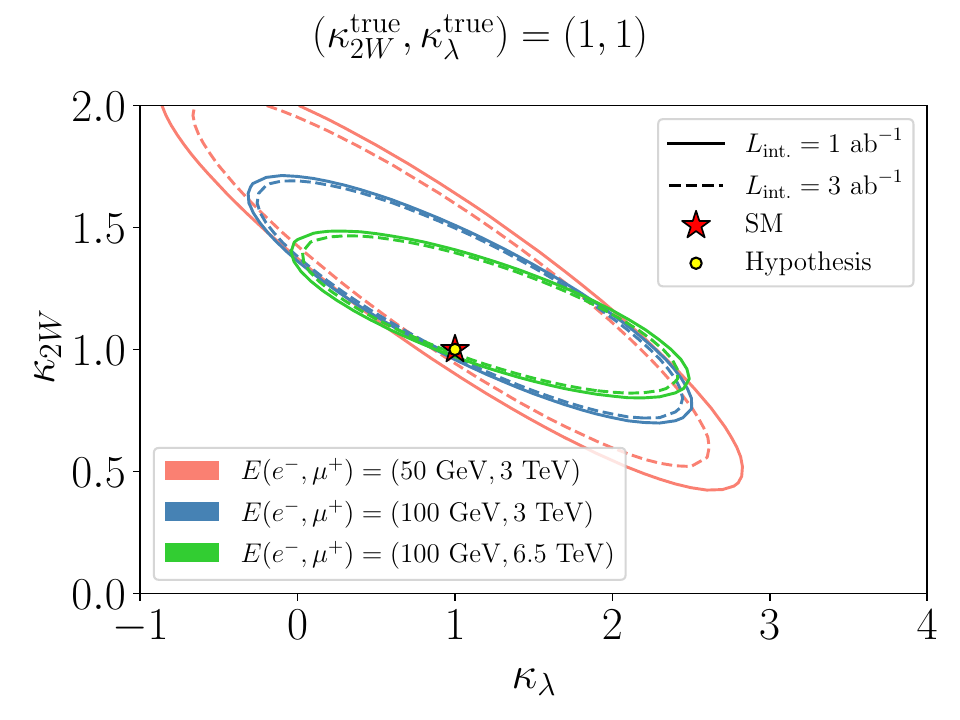}
    \includegraphics[width=0.49\linewidth]{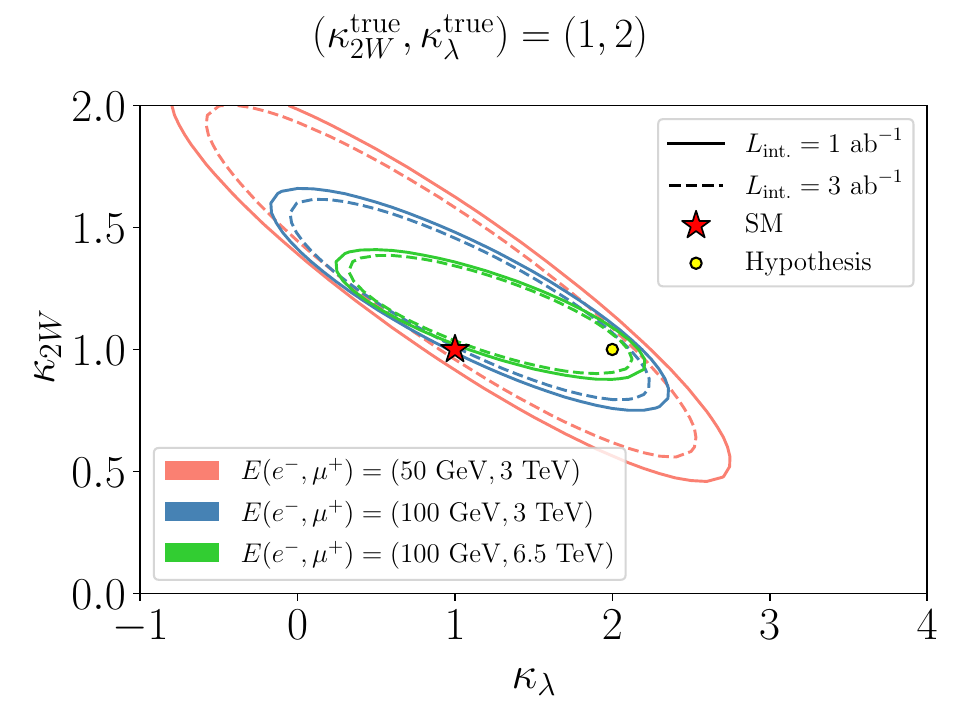}
    \caption{$2\sigma$ constraints on the $\kappa_{2W},\kappa_\lambda$ parameter space for the process $e^- \mu^+ \to h h \nu_e \bar \nu_\mu \to b \bar b b \bar b \nu_e \bar\nu_\mu$ 
    showing the impact of
    improvements in the beam energies and integrated luminosity, where the contours represent the statistical significance over the background including the signal 
    assuming that $\kappa_\lambda=1$, $\kappa_{2W} = 1$ \textbf{(left)} and $\kappa_\lambda=2$, $\kappa_{2W} = 1$ \textbf{(right)}
    is realised in Nature. The $e^-$ and $\mu^+$ beams have polarisations of
    $-70$\% and $+80$\%, respectively. For all contours on both plots we assume $\varepsilon=0.1$. 
    \label{fig:mutristan_improve_comb}}
\end{figure}

\subsubsection{Higgs pair production in $\mu^+ \mu^+$ collisions}
We now proceed to evaluate the sensitivities to the relevant coupling modifiers at the collider option with $\mu^+ \mu^+$ initial states. For this initial state the primary process of interest is di-Higgs production proceeding through $ZZ$-fusion providing direct sensitivity to $\kappa_{2Z}$ and $\kappa_\lambda$. Even though this production process is suppressed by the weak mixing
angle compared to $WW$-fusion, the significant increase in the centre-of-mass energy results in a significantly larger cross-section (\emph{c.f.}~\cref{tab:emu_sg_bg,tab:mumu_sg_bg,fig:crosssections}) compared to the $e^- \mu^+$ case discussed above. We first consider the process
\begin{equation}
    \mu^+ \mu^+ \to h h \mu^+ \mu^+ \to b \bar b b \bar b \mu^+ \mu^+.
\end{equation}
The dependence of the cross-section on $\kappa_{2Z}$ and $\kappa_\lambda$
is shown in the right plot of \cref{fig:xsec_scaling} for a representative case of $\sqrt{s} = 6~\text{TeV}$. The resulting behaviour can again be understood from the $Zh \to Zh$ polarised amplitudes in analogy to \cref{eqn:xsec_scaling}. While the higher COM energy compared to the $e^- \mu^+$ case yields an improved sensitivity to $\kappa_{2Z}$, the $1/s$ suppression of the contribution proportional to $\kappa_\lambda$ compared to the $\kappa_{2Z}$ contribution limits the sensitivity of the cross section to variations of $\kappa_\lambda$.

\begin{figure}[!t]
\centering
\hfill\begin{minipage}{0.32\textwidth}
\centering
\begin{tikzpicture}
\begin{feynman}
    \vertex (e1) at (-1.95, 1.5) {$\large \mu^+$};
    \vertex (mu2) at (-1.95, -1.5) {$\large \mu^+$};
    \vertex (a) at (0, 1.05);
    \vertex (b) at (0.,-1.05);
    \vertex (nu1) at (1.95, 1.5) {$\large \mu^+$};
    \vertex (nu2) at (1.95, -1.5) {$\large \mu^+$};
    \vertex (c) at (0.45, 0);
    \vertex (d) at (1.25, 0);
    \vertex (h1) at (1.65, 0.5) ;
    \vertex (h3) at (2.2, 1.1) {$\large \bar b$};
    \vertex (h2) at (2.15, -0.7) {$\large b$};
    \vertex (g1) at (2.2, 0.1);
    \vertex (b1) at (2.9, 0.5) {$\large \bar b$};
    \vertex (b2) at (2.9, -0.3) {$\large b$};
    \diagram* {
        (e1) -- [fermion] (a) -- [fermion] (nu1),
        (mu2) -- [fermion] (b) -- [fermion] (nu2),
        (a) -- [boson,edge label=$\large Z$] (c) -- [boson,edge label=$\large Z$] (b),
        (c) -- [scalar, edge label=$\large h$] (d),
        (h3) -- [fermion] (h1) -- [fermion] (d) -- [fermion] (h2),
        (h1) -- [gluon] (g1),
        (b1) -- [fermion] (g1) -- [fermion] (b2)
    };
\end{feynman}
\end{tikzpicture}
\end{minipage}\hfill
\begin{minipage}{0.32\textwidth}
\centering
\begin{tikzpicture}
\begin{feynman}
    \vertex (e1) at (-1.95, 1.5) {$\large \mu^+$};
    \vertex (mu2) at (-1.95, -1.5) {$\large \mu^+$};
    \vertex (a) at (0, 1.5);
    \vertex (b) at (0.,-1.5);
    \vertex (nu1) at (1.95, 1.5) {$\large \mu^+$};
    \vertex (nu2) at (1.95, -1.5) {$\large \mu^+$};
    \vertex (c) at (0.3, -0.9);
    \vertex (d) at (0.4, -0.3);
    \vertex (e) at (0.4, 0.3);
    \vertex (f) at (0.3, 0.9);
    \vertex (b1) at (2.4, 0.9) {$\Large b$};
    \vertex (b2) at (2.4, 0.3) {$\Large \bar b$};
    \vertex (b3) at (2.4, -0.3) {$\Large b$};
    \vertex (b4) at (2.4, -0.9) {$\Large \bar b$};
    \diagram* {
        (e1) -- [fermion] (a) -- [fermion] (nu1),
        (mu2) -- [fermion] (b) -- [fermion] (nu2),
        (b) -- [boson, edge label=$\large Z/\gamma$] (c) -- [fermion,edge label=$\large b$] (d) -- [boson, edge label'=$\large Z/\gamma$] (e) -- [fermion,edge label=$\large b$] (f) -- [boson,edge label=$\large Z/\gamma$] (a),
        (c) -- [fermion] (b4),
        (d) -- [anti fermion] (b3),
        (e) -- [fermion] (b2),
        (f) -- [anti fermion] (b1),
    };
\end{feynman}
\end{tikzpicture}
\end{minipage}\hfill\begin{minipage}{0.32\textwidth}
\centering
\begin{tikzpicture}
\begin{feynman}
    \vertex (e1) at (-1.95, 1.5) {$\large \mu^+$};
    \vertex (mu2) at (-1.95, -1.5) {$\large \mu^+$};
    \vertex (a) at (0, 1.5);
    \vertex (b) at (0.,-1.5);
    \vertex (nu1) at (1.95, 1.5) {$\large \mu^+$};
    \vertex (nu2) at (1.95, -1.5) {$\large \mu^+$};
    \vertex (c) at (0.3, -0.75);
    \vertex (d) at (0.4, 0.);
    \vertex (e) at (0.3, 0.75);
    \vertex (f) at (1.25, 0);
    \vertex (b1) at (2.4, 0.9) {$\Large b$};
    \vertex (b2) at (2.4, 0.3) {$\Large \bar b$};
    \vertex (b3) at (2.4, -0.3) {$\Large b$};
    \vertex (b4) at (2.4, -0.9) {$\Large \bar b$};
    \diagram* {
        (e1) -- [fermion] (a) -- [fermion] (nu1),
        (mu2) -- [fermion] (b) -- [fermion] (nu2),
        (b) -- [boson, edge label=$\large Z/\gamma$] (c) -- [fermion,edge label=$\large b$] (d)  -- [fermion] (e) -- [boson,edge label=$\large Z/\gamma$] (a),
        (c) -- [fermion] (b4),
        (d) -- [boson, edge label=$\large Z/\gamma$] (f),
        (e) -- [anti fermion] (b1),
        (b2) -- [fermion] (f) -- [fermion] (b3),
    };
\end{feynman}
\end{tikzpicture}
\end{minipage}

\caption{Representative Feynman diagrams for background processes to Higgs pair production at $\mu^+ \mu^+$ collisions.
}
\label{fig:feyndiagsbgmu}
\end{figure}
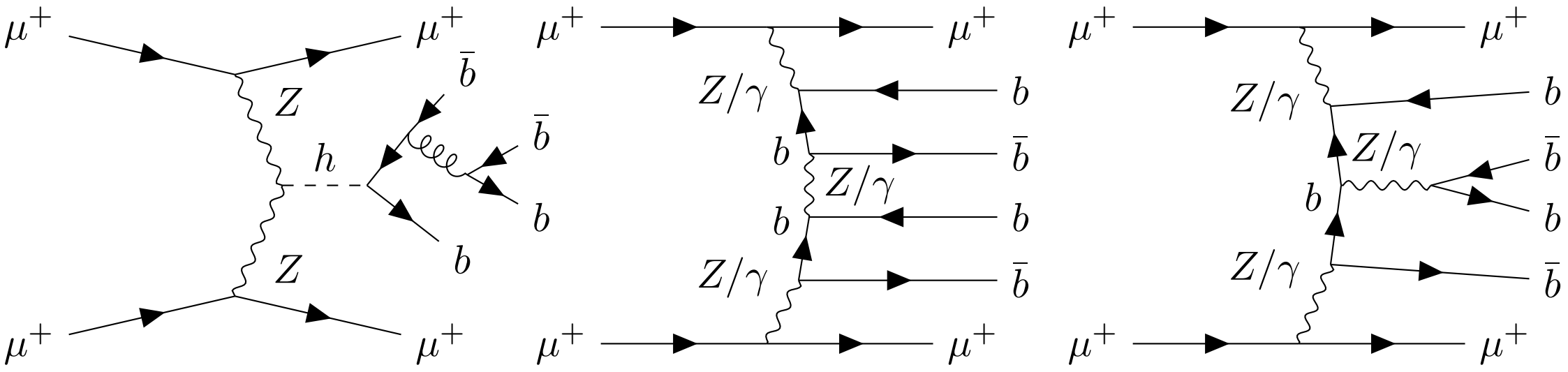

In our analysis events are generated for the signal and background processes (\emph{c.f.}~\cref{fig:feyndiagsbgmu}) with generator cuts of $p_T^b > 20~\text{GeV}$, $|\eta_b| < 2.5$ for high-energy centrally-located $b$-jets and of $p_T^\mu > 20~\text{GeV}$, $|\eta_\mu| > 2.5$ for
forward muons. 
At the analysis level, we require $4$ centrally located $b$-jets with $p_T^b > 25~\text{GeV}$. The four $b$-quark invariant mass is reconstructed from the final state $b$ quarks, and is required to be $M_{4b} > 200~\text{GeV}$. The resulting cross-sections and acceptances of the signal (for $\kappa_{2Z,\lambda}=1$) and background processes are shown in \cref{tab:mumu_sg_bg}. We then evaluate the statistical sensitivities with the same
methodology as before (see Eqs.~(\ref{eq:numevents})--(\ref{eq:senssyst})). 

\begin{table}[!htpb]
    \centering
    \begin{tabular}{|c|c|c|c|c|}
    \hline
        Process & \texttt{MadGraph} Command & $\sigma$~[fb] &  $A$ & $\sigma\times A$~[fb]\\
        \hline
        
        Signal & \texttt{mu+ mu+ > h h mu+ mu+, h > b b\mytexttilde} &  0.187 & 0.87 & 0.163\\
        Background & \texttt{mu+ mu+ > b b\mytexttilde~b b\mytexttilde~mu+ mu+ QCD=2 QED=6} &  0.541 & 0.005 & 0.0028\\
        \hline
    \end{tabular}
    \caption{
    The signal (for $\kappa_{2Z,\lambda}=1$) and the background processes for di-Higgs production in $\mu^+ \mu^+$ collisions, the relevant commands used within \texttt{Madgraph5} for event generation, their cross-sections, acceptances ($A$) after kinematic cuts, and the final cross-section after cuts.}
    \label{tab:mumu_sg_bg}
\end{table} 

With the cut and count analysis, the signal for the case of the SM can be observed over a background-only hypothesis for an integrated luminosity of $150~\text{fb}^{-1}$
with a statistical significance of $\mathcal{S}\sim 5\sigma$ for a systematic uncertainty of $\varepsilon=0$
and with $\mathcal{S}_{\text{syst.}}\sim 4.8 \sigma$ for a systematic uncertainty of $\varepsilon=10\%$. As in the case of
$e^- \mu^+$ collisions we can therefore expect that an SM signal of Higgs pair production should also be observable with
$\mu^+ \mu^+$ collisions at $\mu$TRISTAN.

\begin{figure}[th]
    \centering
    \includegraphics[width=0.48\linewidth]{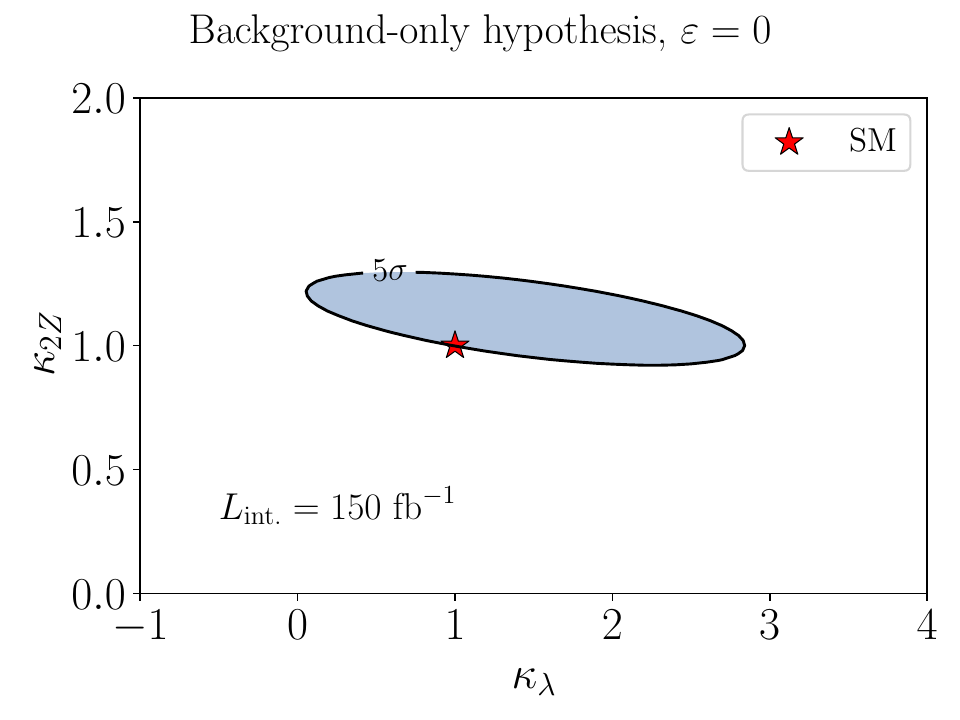}
    \includegraphics[width=0.48\linewidth]{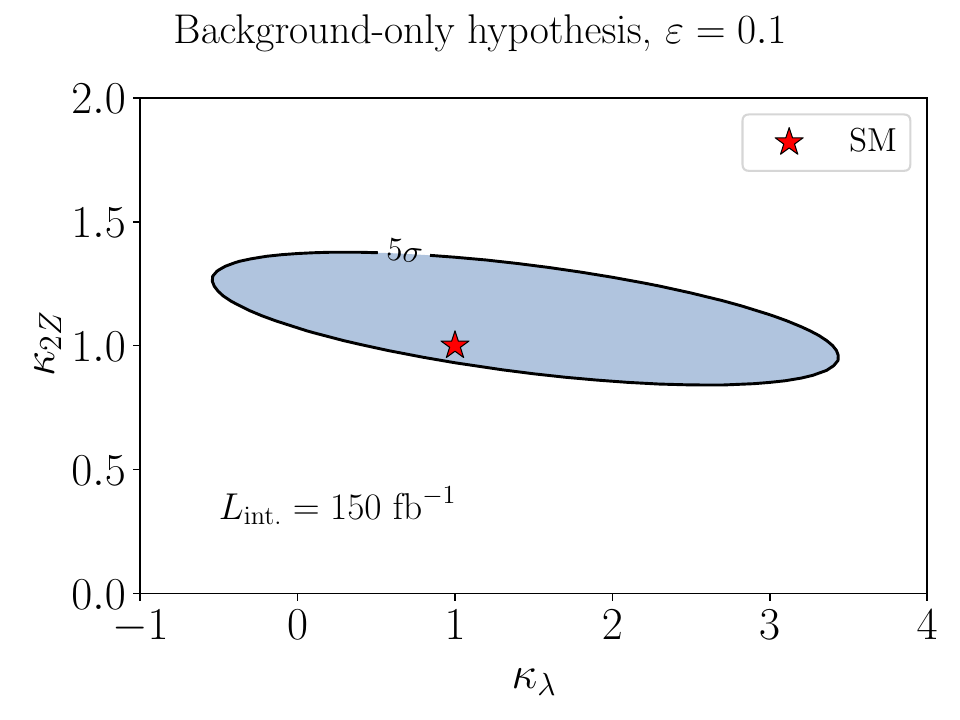}
    \caption{Constraints on the $\kappa_{2Z},~\kappa_\lambda$ parameter space from the process $\mu^+ \mu^+ \to h h \mu^+ \mu^+ \to b \bar b b \bar b \mu^+ \mu^+$ for values of the systematic uncertainty of $\varepsilon = 0$ \textbf{(left)} and $\varepsilon = 0.1$ \textbf{(right)}.
    The contours represent the $5\sigma$ statistical significance over the background-only hypothesis. The energy and the polarisation of the $\mu^+$ beams are 3~TeV and $+80$\%, respectively.
    \label{fig:mumutev_bg_only}}
\end{figure}
\begin{figure}[th]
    \centering
    \includegraphics[width=0.48\linewidth]{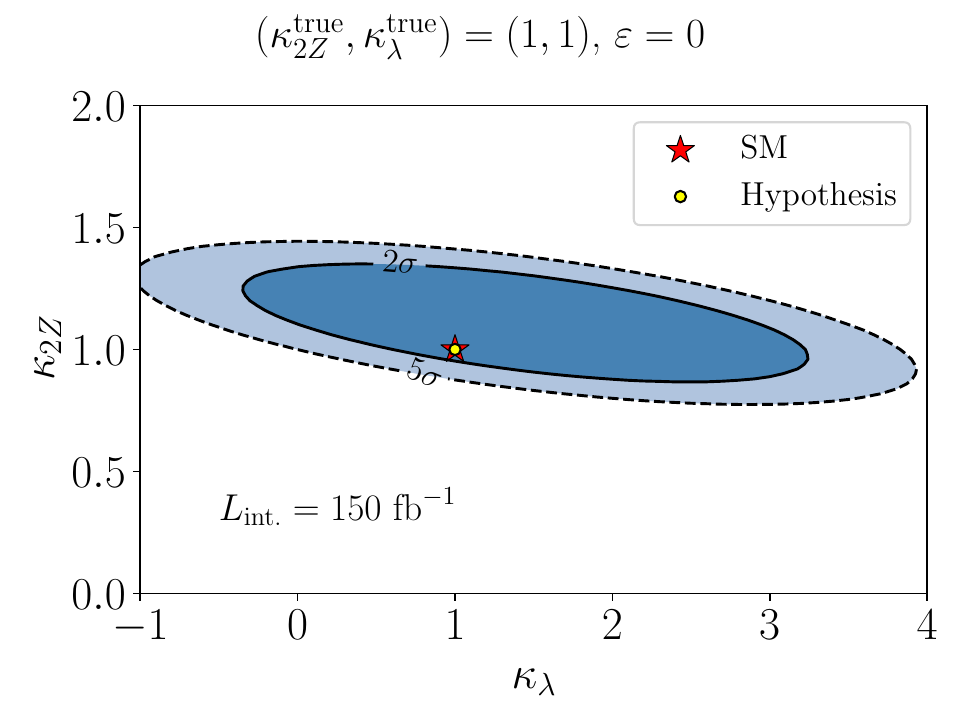}
    \includegraphics[width=0.48\linewidth]{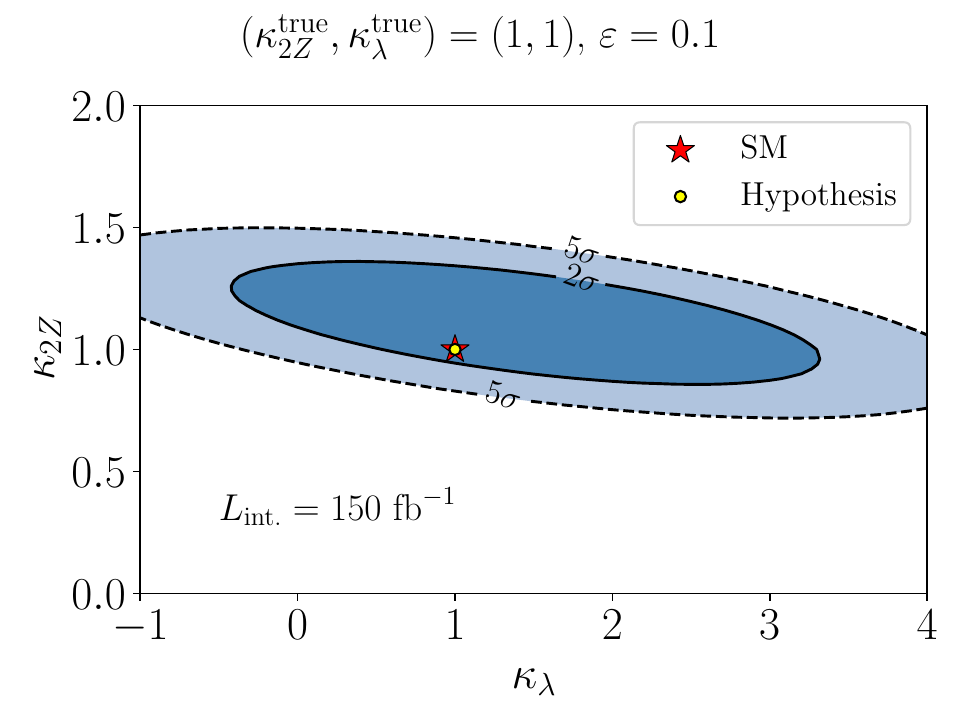}
    \caption{Constraints on the $\kappa_{2Z},~\kappa_\lambda$ parameter space from the process $\mu^+ \mu^+ \to h h \mu^+ \mu^+ \to b \bar b b \bar b \mu^+ \mu^+$ for values of the systematic uncertainty of $\varepsilon = 0$ \textbf{(left)} and $\varepsilon = 0.1$ \textbf{(right)}. The contours represent the statistical significance over the background including the SM-like signal assuming that $\kappa_\lambda=1$, $\kappa_{2Z} = 1$ is
    realised in Nature. The energy and the polarisation of the $\mu^+$ beams are 3~TeV and $+80$\%, respectively.
    \label{fig:mumutev_sg_kl_1}}
\end{figure}
\begin{figure}[th]
    \centering
    \includegraphics[width=0.48\linewidth]{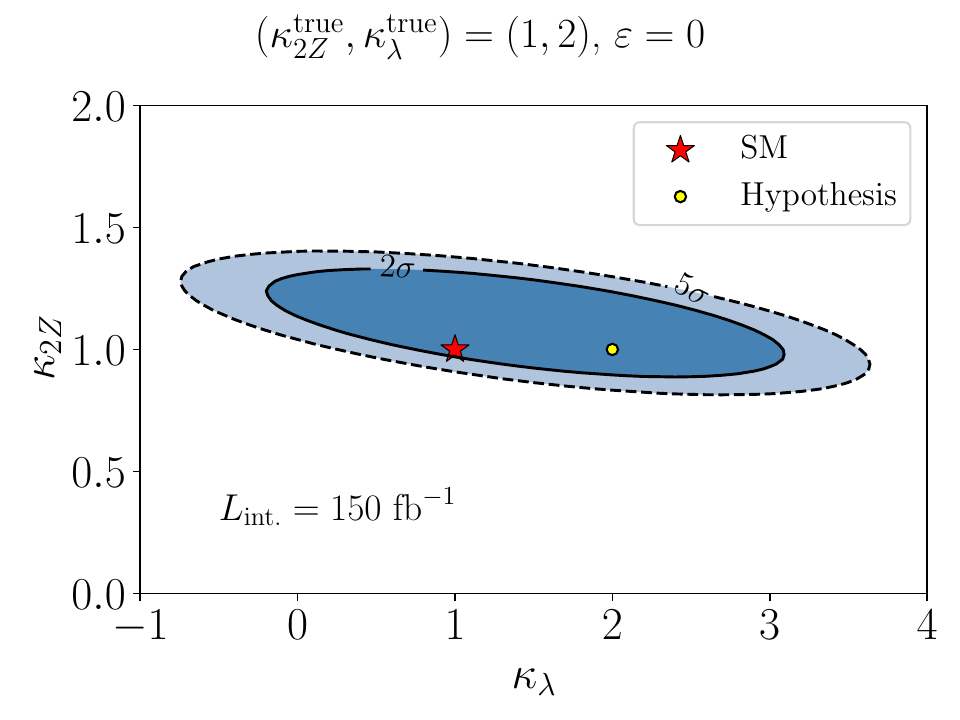}
    \includegraphics[width=0.48\linewidth]{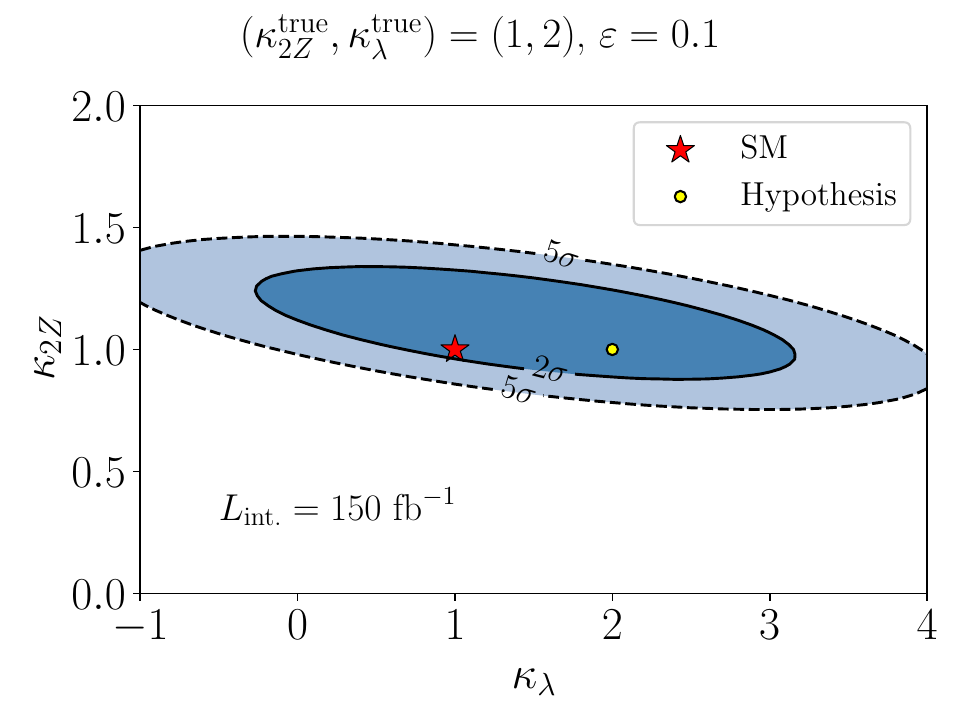}
    \caption{Constraints on the $\kappa_{2Z},~\kappa_\lambda$ parameter space from the process $\mu^+ \mu^+ \to h h \mu^+ \mu^+ \to b \bar b b \bar b \mu^+ \mu^+$ for values of the systematic uncertainty of $\varepsilon = 0$ \textbf{(left)} and $\varepsilon = 0.1$ \textbf{(right)}. The contours represent the statistical significance over the background including the signal assuming that $\kappa_\lambda=2$, $\kappa_{2Z} = 1$ is realised in Nature. The energy and the polarisation of the $\mu^+$ beams are 
    3~TeV and $+80$\%, respectively.
    \label{fig:mumutev_sg_kl_2}}
\end{figure}

We proceed to assess the sensitivities to
the coupling modifiers $\kappa_{2Z}$ and $\kappa_\lambda$ for the three considered cases as before. Our results are shown in Figs.~\ref{fig:mumutev_bg_only}--\ref{fig:mumutev_sg_kl_2}. One can again see that the exclusion contours follow the cross-section behaviour with the coupling modifiers. In the $\kappa_\lambda$ direction, one can expect significant improvements compared to the current bounds from the LHC, but the higher COM energy results in (see the discussion above) weaker constraints compared to the $e^- \mu^+$ case. On the other hand, along the $\kappa_{2Z}$ direction, due to the higher COM energy one can expect a large improvement compared to current bounds, resulting in constraints that are comparable to the ones achievable for $\kappa_{2V}$ at the HL-LHC (as discussed above, the bounds on $\kappa_{2V}$ at the HL-LHC are expected to be of $O(10\%)$). In our considered scenario, with an integrated luminosity of $L_{\text{int.}} = 150~\text{fb}^{-1}$, the $1\sigma$ bounds on $\kappa_{2Z}$ for the case of the SM hypothesis, where the
di-Higgs production process with $\kappa_{2V,\lambda} = 1$ is included in the background, at $\sqrt{s} = 6~\text{TeV}$, assuming a fixed value of $\kappa_\lambda=1$, and for $\varepsilon=0.1$, are
\begin{equation}
    \kappa_{2Z} \in [0.95,1.26].
\end{equation}
For the case shown in Fig.~\ref{fig:mumutev_sg_kl_2} where $\kappa_\lambda=2$, $\kappa_{2Z} = 1$ is realised in Nature slightly stronger bounds on $\kappa_\lambda$ can be inferred than for the case where the SM is realised in Nature (Fig.~\ref{fig:mumutev_sg_kl_1}).

\begin{figure}[th]
    \centering
    \includegraphics[width=0.49\linewidth]{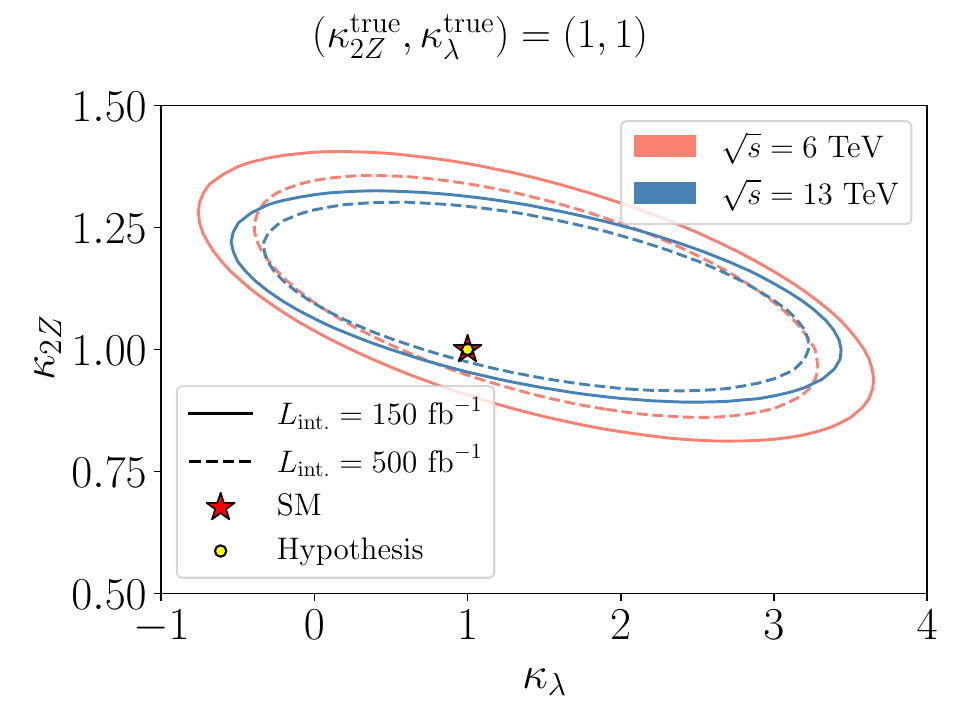}
    \includegraphics[width=0.49\linewidth]{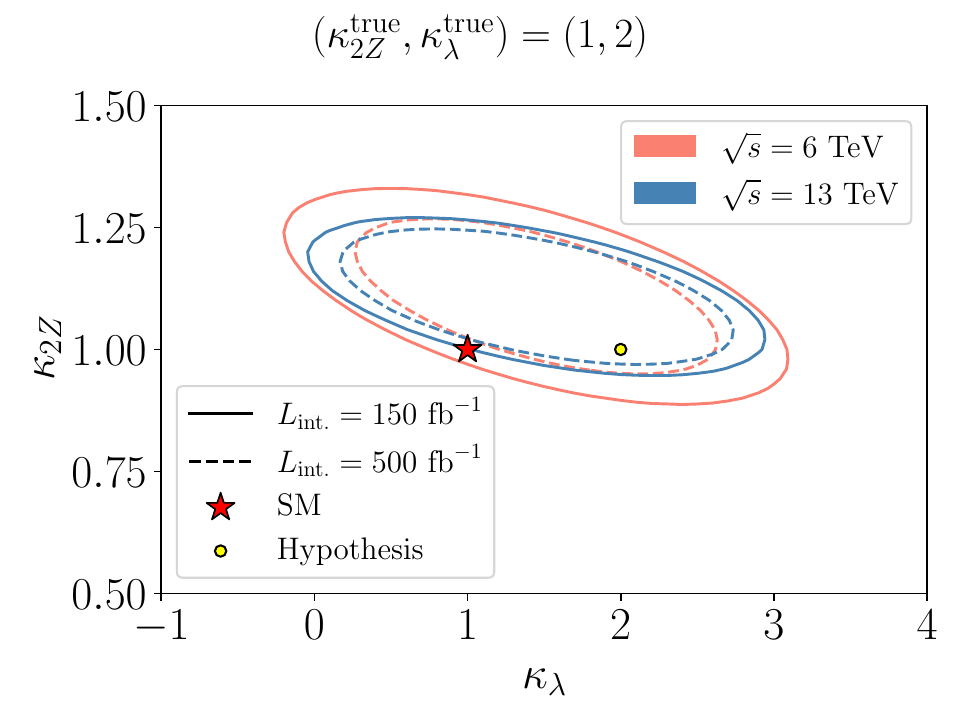}
    \caption{$2\sigma$ constraints on the $\kappa_{2Z},\kappa_\lambda$ parameter space from the process $\mu^+ \mu^+ \to h h\mu^+\mu^+ \to b \bar b b \bar b \mu^+ \mu^+$, showing the impact of
    improvements in the beam energies and integrated luminosity, 
    where the contours represent the statistical significance over the background including the signal 
    assuming that $\kappa_\lambda=1$, $\kappa_{2Z} = 1$ \textbf{(left)} and $\kappa_\lambda=2$, $\kappa_{2Z} = 1$ \textbf{(right)} is realised in Nature. The $\mu^+$ beams have a polarisation of  $+80$\%. For all contours on both plots we assume $\varepsilon=0.1$. 
    \label{fig:mumutev_combined_improvements}}
\end{figure}

Also for this collider configuration we investigate how the bounds would improve with a higher COM energy and larger integrated luminosity, see \cref{fig:mumutev_combined_improvements}. Qualitatively one of course expects that a higher COM energy yields improved constraints on $\kappa_{2Z}$, while an increased integrated luminosity should give rise to improvements on both coupling modifiers. Focusing here specifically on the $\kappa_{2Z}$ direction we obtain for the case where $\kappa_{\lambda} = 1$, $\kappa_{2Z} = 1$ is realised in Nature for $\sqrt{s} = 13~\text{TeV}$ and $L_{\text{int.}} = 500~\text{fb}^{-1}$
expected bounds of 
\begin{equation}
\kappa_{2Z} \in [0.99,1.12] .
\end{equation}
These bounds are obtained fixing $\kappa_\lambda=1$ and for $\varepsilon=0.1$. Thus, in this case the determination of $\kappa_{2Z}$ at $\mu$TRISTAN could improve on the determination of $\kappa_{2V}$ at the HL-LHC.

\subsubsection{Higgs pair production in association with a $W^+$ boson}
\begin{figure}[th]
    \centering
    \includegraphics[width=0.6\linewidth]{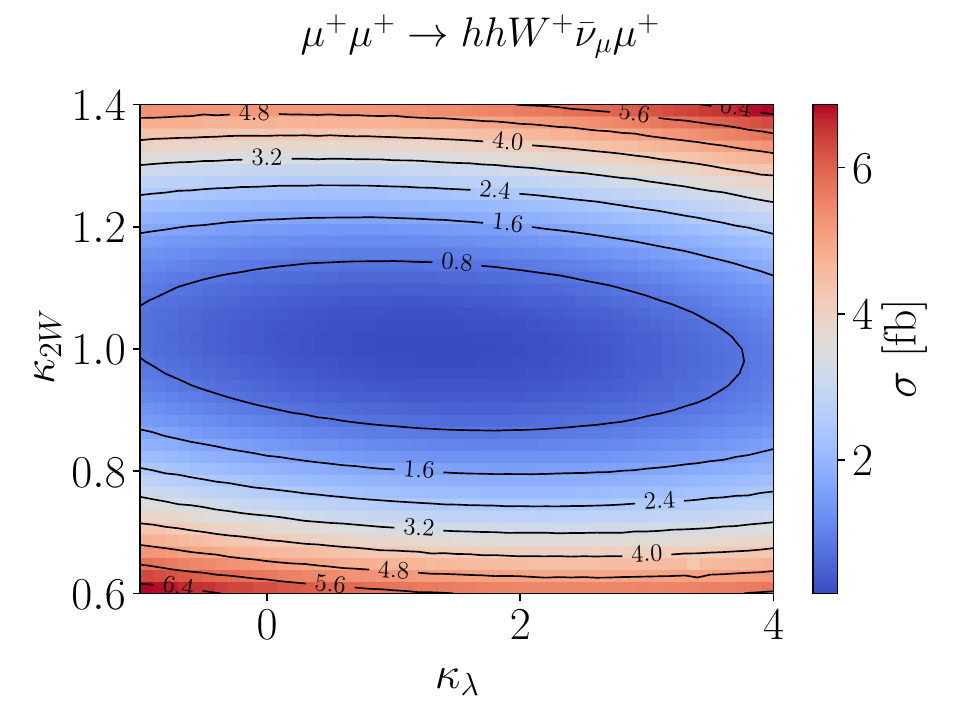}
    \caption{Dependence of the cross-section for
    the $W$-associated production of di-Higgs in $\mu^+ \mu^+$ collisions,
    $\mu^+ \mu^+ \to h h W^+ \bar \nu_\mu \mu^+$,
    on the coupling modifiers 
    $\kappa_\lambda$ and $\kappa_{2W}$.  The energy of the colliding $\mu^+$ beams is set to 3~TeV, polarised at $+80$\%.}
    \label{fig:wassociatedxsec}
\end{figure}

We now proceed to qualitatively analyse the process of photon-induced di-Higgs production with an associated $W$-boson,
\begin{equation}
    \mu^+ \mu^+ \to h h W^+ \bar \nu_\mu \mu^+.
\end{equation}
This process proceeds via $WW$ fusion giving 
access to $\kappa_{2W}$ and $\kappa_\lambda$, 
see \cref{fig:feyndiagssgmuassociated}. 
Compared to the $e^-\mu^+$ process mediated by $WW$ fusion discussed above, at the higher COM energy for the $\mu^+ \mu^+$ one expects an improved sensitivity in the $\kappa_{2W}$ direction relative to the $\kappa_\lambda$
direction. These features are indeed clearly visible in the cross-section predictions shown in  \cref{fig:wassociatedxsec}. 

Because of the complicated final state of the $W$-associated process, we restrict our analysis to a qualitative estimate of how far the relevant coupling modifiers can be constrained using this process. Specifically, we focus on the Higgs-boson decays in the final state into two $b$ quarks, and the $W^+$-boson decays into two hadronic jets, representative of a clean final state in the lepton collider environment of $\mu$TRISTAN. To this end, we generate the production cross-section of the process ($\mu^+ \mu^+ \to h h W^+ \mu^+ \bar\nu_\mu$) as a function of $\kappa_{2W}$ and $\kappa_\lambda$ with
\texttt{MadGraph5} and multiply the obtained results with the corresponding branching ratios of the considered decays. To assess the constraints on the parameter space, we construct the following $\chi^2$-statistic
\begin{equation}
    \chi^2(\kappa_{2W},\kappa_{\lambda}) = \frac{(L_{\text{int.}} \sigma(\kappa_{2W},\kappa_{\lambda}) - L_{\text{int.}}\sigma_{\text{hyp.}})^2}{L_{\text{int.}}\sigma_{\text{hyp.}}}.
    \label{eqn:chisq}
\end{equation}
Here, $\sigma(\kappa_{2W},\kappa_\lambda)$ represents the cross-section dependence of the full process (with the branching ratios multiplied) as a function of the coupling modifiers $\kappa_{2W},~\kappa_\lambda$, while $\sigma_\text{hyp.}$ represents the numerical cross-section for the null-hypothesis considered (i.e.\ the cross-sections for the values of the coupling modifiers that we assume to be realised in Nature), and $L_\text{int.}$ is the integrated luminosity. 
In order to account for
uncertainties resulting from systematics (for example from uncertainties in the integrated luminosity, and detector effects), we scale the cross-sections as $\sigma\equiv \sigma(1+\varepsilon)$, where $\varepsilon$ represents the systematic uncertainty. 

\begin{figure}[th]
    \centering
    \includegraphics[width=0.48\linewidth]{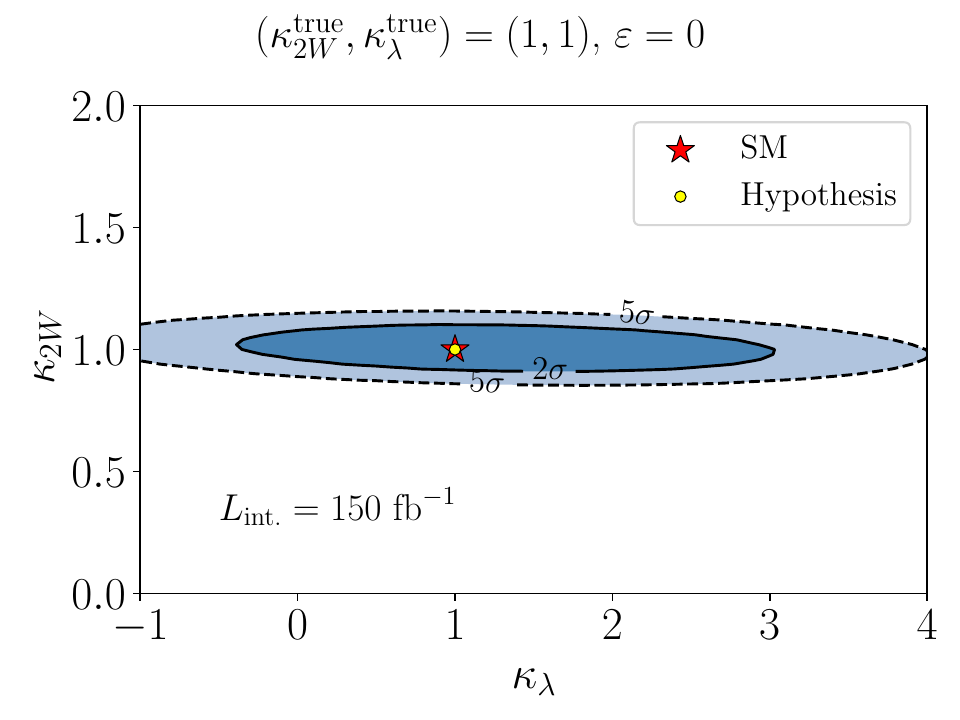}
    \includegraphics[width=0.48\linewidth]{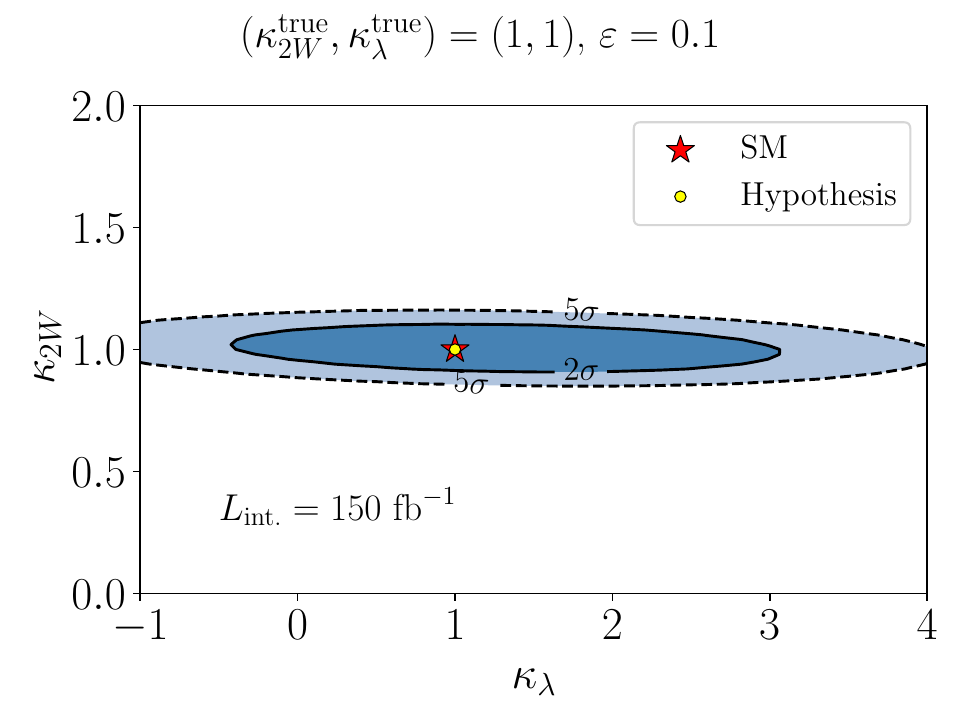}
    \caption{Constraints on the $\kappa_{2W},~\kappa_\lambda$ parameter space from the process $\mu^+ \mu^+ \to h h W^+ \bar\nu_\mu\mu^+ \to 4b\,2j\,\bar\nu_\mu\mu^+$ obtained directly from the $\chi^2$-statistic in \cref{eqn:chisq} for values of the systematic uncertainty of $\varepsilon = 0$ \textbf{(left)} and $\varepsilon = 0.1$ \textbf{(right)} and assuming that
    $\kappa_\lambda=1$, $\kappa_{2W} = 1$ is
    realised in Nature. The energy and the polarisation of the $\mu^+$ beams are 3~TeV and $+80$\%, respectively.        \label{fig:mumutev_wassociated_sg_kl_1}}
\end{figure}

\begin{figure}[th]
    \centering
    \includegraphics[width=0.48\linewidth]{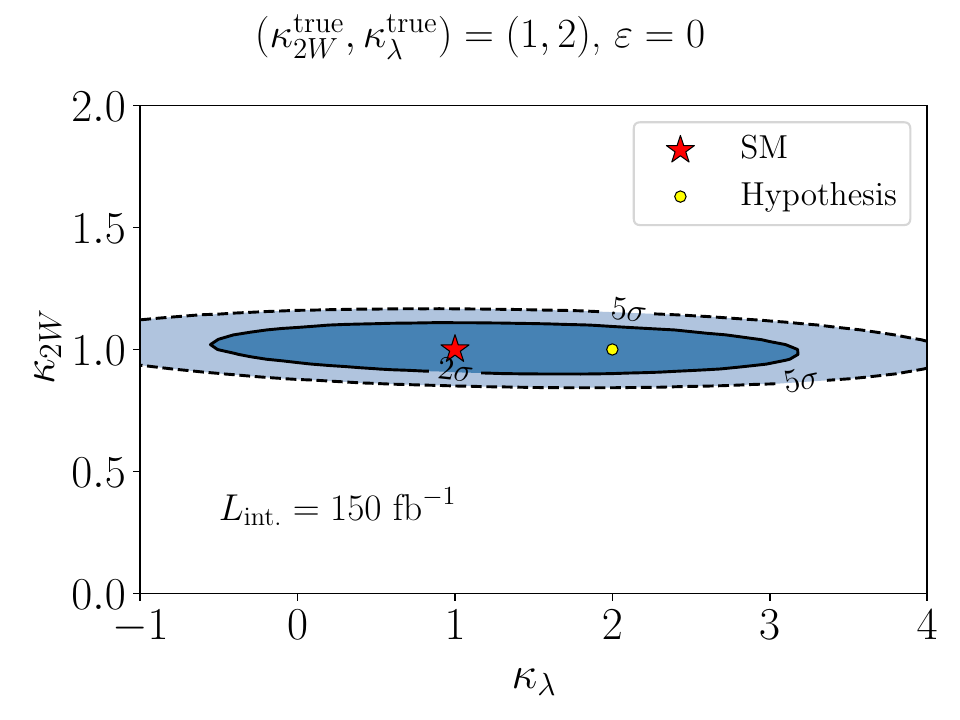}
    \includegraphics[width=0.48\linewidth]{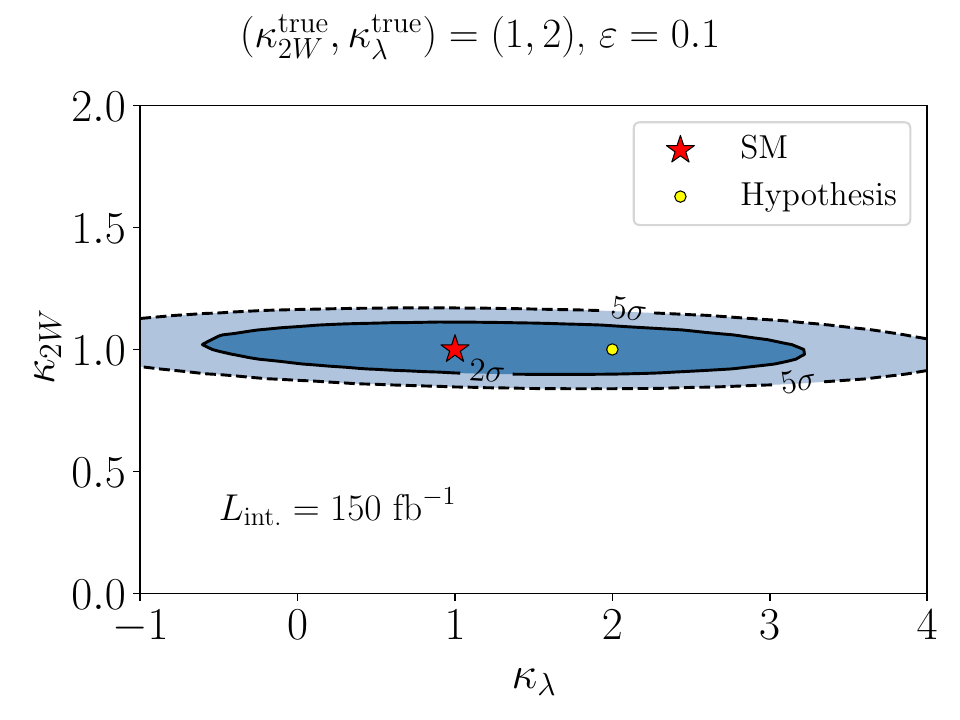}
    \caption{Constraints on the $\kappa_{2W},~\kappa_\lambda$ parameter space from the process $\mu^+ \mu^+ \to h h W^+ \bar\nu_\mu\mu^+\to 4b\,2j\,\bar\nu_\mu\mu^+$ obtained directly from the $\chi^2$-statistic in \cref{eqn:chisq} for values of the systematic uncertainty of $\varepsilon = 0$ \textbf{(left)} and $\varepsilon = 0.1$ \textbf{(right)} and assuming that
    $\kappa_\lambda=2$, $\kappa_{2W} = 1$ is
    realised in Nature. The energy and the polarisation of the $\mu^+$ beams are 3~TeV and $+80$\%, respectively.
    \label{fig:mumutev_wassociated_sg_kl_2}}
\end{figure}

The constraints on the $\kappa$-parameter space using this $\chi^2$ statistic are shown
for $L_\text{int.}=150~\text{fb}^{-1}$ in \cref{fig:mumutev_wassociated_sg_kl_1} for 
the null-hypothesis where $(\kappa_{2W},\kappa_\lambda)=(1,1)$ is realised in Nature, and in \cref{fig:mumutev_wassociated_sg_kl_2} for the null-hypothesis where $(\kappa_{2W},\kappa_\lambda)=(1,2)$ is realised in Nature. One can notice that in both cases, due to the increased COM energy compared to the $e^-\mu^+$ initial state, the bounds are relatively loose in the $\kappa_\lambda$ direction, resulting from the suppression of the contribution proportional to $\kappa_\lambda$ from the $s$-channel propagator relative to the contribution that is proportional to $\kappa_{2W}$. On the other hand, along the $\kappa_{2W}$ direction an enhanced sensitivity due to the increased COM energy is clearly visible in comparison to the constraints on $\kappa_{2W}$ resulting from the $e^-\mu^+$ configuration. For example, for the null-hypothesis with $(\kappa_{2W},\kappa_\lambda)=(1,1)$ and an integrated luminosity of $L_\text{int.} = 150~\text{fb}^{-1}$, the $1\sigma$ bounds on $\kappa_{2W}$ (fixing $\kappa_\lambda=1$, and for $\varepsilon=0.1$) is
\begin{equation}
    \kappa_{2W} \in [0.93,1.08],
\end{equation}
which again indicates the potential to improve on the determination of $\kappa_{2V}$ at the HL-LHC. 

\begin{figure}[th]
    \centering
    \includegraphics[width=0.49\linewidth]{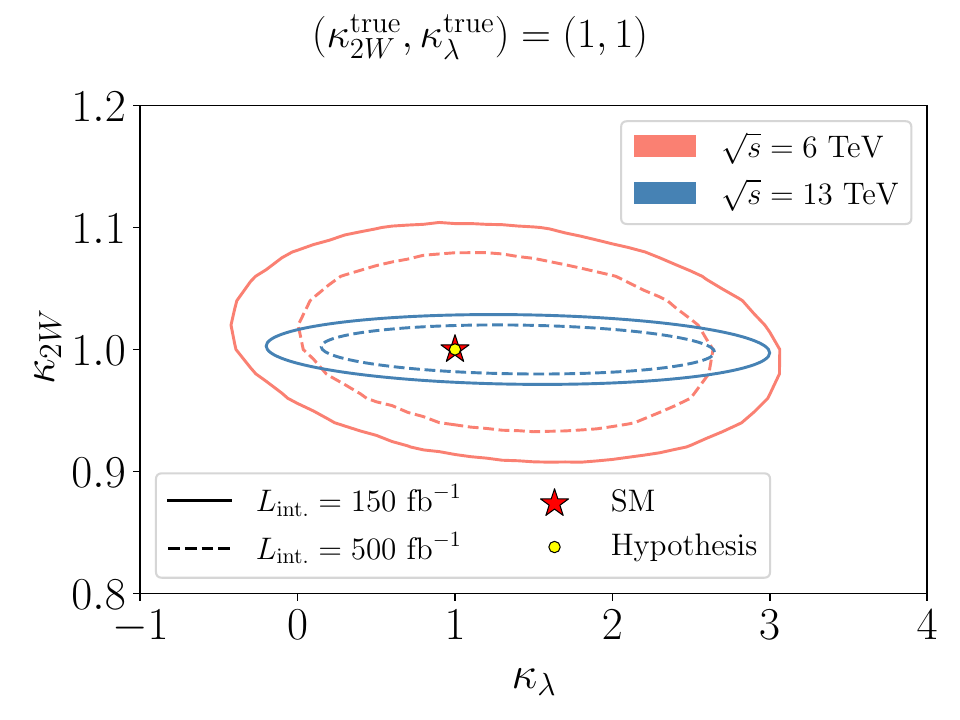}
    \includegraphics[width=0.49\linewidth]{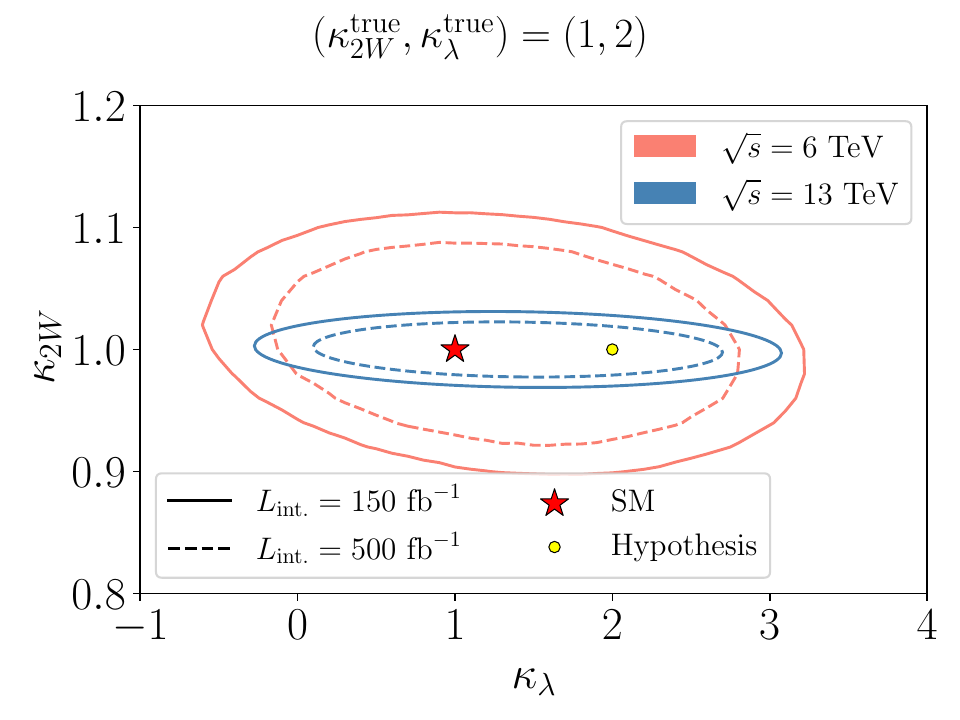}
    \caption{$2\sigma$ constraints on the $\kappa_{2W},\kappa_\lambda$ parameter space from the process $\mu^+ \mu^+ \to h h W^+ \bar\nu_\mu\mu^+\to 4b\,2j\,\bar\nu_\mu\mu^+$, showing the impact of
    improvements in the beam energies and integrated luminosity, 
    where the contours are obtained from the $\chi^2$-statistic (\cref{eqn:chisq})
    assuming that $\kappa_\lambda=1$, $\kappa_{2W} = 1$ \textbf{(left)} and $\kappa_\lambda=2$, $\kappa_{2W} = 1$ \textbf{(right)}
    is realised in Nature.
    The $\mu^+$ beams have a polarisation of  $+80$\%.
    For all contours on both plots we assume $\varepsilon=0.1$.
\label{fig:mumutev_wassociated_combined_improvements}}
\end{figure}

Also in this case we investigate
how the bounds would improve with a higher COM energy and larger integrated luminosity, considering a scenario where one could
reach $\sqrt{s} = 13~\text{TeV}$ using the LHC tunnel to accelerate the $\mu^+$. \cref{fig:mumutev_wassociated_combined_improvements} shows the combined improvements for the constraints on the coupling modifiers under consideration with increased COM energy
and integrated luminosity, for the cases where  
$\kappa_\lambda=1$, $\kappa_{2W} = 1$ and
$\kappa_\lambda=2$, $\kappa_{2W} = 1$ is
realised in Nature. The figure further elucidates the fact that even though 
the increased COM energy yields barely any improvement along the $\kappa_\lambda$ direction, a significant improvement would be achieved in the precision of $\kappa_{2W}$. For example, for the case where $\kappa_\lambda=1$, $\kappa_{2W} = 1$ is realised in Nature we obtain for $\sqrt{s} = 13~\text{TeV}$ and $L_\text{int.} = 500~\text{fb}^{-1}$ the expected $1\sigma$ bounds on $\kappa_{2W}$ (assuming $\kappa_\lambda$ is fixed to 1, and $\varepsilon=0.1$) of
\begin{equation}
    \kappa_{2W} \in [0.99,1.01] .
\end{equation}
These bounds are significantly better than the expected results at the HL-LHC and comparable to the prospective precisions at future colliders with high partonic COM energy like the FCC-hh and the proposed muon collider~\cite{Englert:2023uug,Forslund:2022xjq,deBlas:2025gyz}.

\section{Conclusions}
\label{sec:conc}

The determination of the properties of the detected Higgs boson is crucial for exploring the nature of electroweak symmetry breaking. While single Higgs production processes at the LHC have provided very valuable information about the Higgs couplings to gauge bosons and fermions, processes where at least two Higgs bosons are produced are needed to gain information about the Higgs potential via the Higgs self-couplings and about the quartic interactions between two Higgs bosons and two gauge bosons, 
$\kappa_{2W}$ and $\kappa_{2Z}$, and the (effective) quartic interactions between two Higgs bosons and two top quarks, $\kappa_{tt}$. Significant progress is expected in this context from the analysis of the Run~3 data of the LHC and from the HL-LHC. Regarding the physics capabilities of proposed future colliders it is important to assess to what extent they can improve on the projected results for the HL-LHC.  

Motivated by this, in this work we have investigated the prospects for probing Higgs pair production at a proposed $\mu$TRISTAN collider, focusing on the sensitivity to multi-Higgs coupling modifiers, namely the Higgs trilinear self-coupling modifier $\kappa_\lambda$ and the quartic gauge-Higgs coupling modifiers $\kappa_{2W}$ and $\kappa_{2Z}$. Unlike single-Higgs production, the processes for the different $\mu$TRISTAN collider configurations depend simultaneously on either $\kappa_\lambda$ and $\kappa_{2W}$ or on $\kappa_\lambda$ and $\kappa_{2Z}$, 
making the joint determination of the involved two coupling modifiers as well as the sensitivity to possible deviations between $\kappa_{2W}$ and $\kappa_{2Z}$ 
an important part of the analysis. We have considered the asymmetric $e^-\mu^+$ configuration, as well as the $\mu^+\mu^+$ configuration. Besides the reference design we have also investigated the possible gain from a higher-energy option that could potentially be based on the CERN infrastructure.

For $e^-\mu^+$ collisions, we have investigated Higgs pair production through $WW$ fusion, followed by the decay of the Higgs bosons into the 4$b$-quark final state. A cut-and-count analysis, including the relevant irreducible background, yields a statistical significance of approximately $5.8\sigma$ for the SM signal, which is reduced to about $5.0\sigma$ if a $10\%$ systematic uncertainty is included. The obtained expected constraints in the $(\kappa_\lambda, \kappa_{2W})$ parameter space for the cases where either the SM or a scenario with $\kappa_\lambda = 2$ is realised in Nature indicate the sensitivity of this channel for a simultaneous determination of the two coupling modifiers $\kappa_\lambda$ and $\kappa_{2W}$. For the case where the SM is assumed to be realised in Nature we find the $1\sigma$ range of $\kappa_\lambda \in [0.9,1.7]$ for $\kappa_{2W} = 1$. While these expected bounds are somewhat weaker than the projected bounds at the HL-LHC, it should be noted that the latter bounds rely on the assumption $\kappa_{tt} = 0$.

For the $\mu^+ \mu^+$ configuration, we have first explored the neutral-current process $\mu^+\mu^+\to hh\mu^+\mu^+$, which probes the $ZZ\to hh$ scattering amplitude. The event selection suppresses the background sufficiently to retain a significance of around $5\sigma$ for the SM signal, with a modest reduction if systematic uncertainties are taken into account. As expected bounds for $\kappa_{2Z}$ we have found the $1\sigma$ range of $\kappa_{2Z} \in [0.95,1.26]$ for $\kappa_\lambda = 1$. This sensitivity is similar to the one that is projected for $\kappa_{2V}$ at the HL-LHC, but at $\mu$TRISTAN this result refers to a direct determination of $\kappa_{2Z}$ without assumptions about its relation to $\kappa_{2W}$. At the higher-energy configurations, while the sensitivity to $\kappa_\lambda$ is comparatively weaker due to the lower integrated luminosity in combination with
the $s$-channel suppression of the contribution proportional to $\kappa_\lambda$ relative to the one proportional to $\kappa_{2Z}$, the resulting bounds on $\kappa_{2Z}$ are significantly improved. For example, at $\sqrt{s}=13$~TeV and an integrated luminosity of $500$~fb$^{-1}$, the allowed $1\sigma$ range approximately improves to $\kappa_{2Z}\in[0.99,1.12]$ for $\kappa_\lambda=1$. 

We have furthermore investigated the collider reach of the associated production process $\mu^+\mu^+\to hhW^+\mu^+\bar{\nu}_\mu$. While in our study this channel has not been subjected to the same event-level analysis as the other channels, its cross-section dependence provides a further handle on the Higgs couplings. In particular, for $\kappa_\lambda=1$, we have found as projected sensitivity to $\kappa_{2W}$ the approximate $1\sigma$ range of
$\kappa_{2W} \in [0.93,1.08]$. This improves for the higher-energy configuration with 
$\sqrt{s}=13$~TeV and an integrated luminosity of $500$~fb$^{-1}$ to $\kappa_{2W} \in [0.99,1.01]$. This range is comparable to the expected sensitivities at the proposed FCC-hh or a 10~TeV muon collider. 

Our results illustrate the complementarity of the different $\mu$TRISTAN configurations and production channels in probing the Higgs sector. While the $e^-\mu^+$ channel in particular provides sensitivity to the trilinear Higgs self-coupling through $WW$ fusion, the $\mu^+\mu^+$ channels yield information on the quartic gauge-gauge-Higgs-Higgs interactions which in particular can be used to separately probe $\kappa_{2W}$ and $\kappa_{2Z}$. While in the different channels at $\mu$TRISTAN a simultaneous determination of $\kappa_\lambda$ and either $\kappa_{2W}$ or $\kappa_{2Z}$ is required that takes into account the relevant correlations, at the HL-LHC the sensitivity to $\kappa_\lambda$ is in particular affected by the correlation of $\kappa_\lambda$ to $\kappa_{tt}$. Since the latter quantity does not enter the processes at $\mu$TRISTAN at leading order, the results obtainable at $\mu$TRISTAN are complementary to the ones at the HL-LHC. The ability of $\mu$TRISTAN to determine $\kappa_{2W}$ and $\kappa_{2Z}$ independently of each other provides an additional handle for testing extended scalar sectors with custodial symmetry violation. This further elucidates the fact that the physics reach of $\mu$TRISTAN is not simply restricted to its capabilities in determining the mentioned Higgs couplings, but also extends to testing the structure and symmetries of the scalar sector. 

\section*{Acknowledgements}
We thank Johannes Braathen, Johanna Matthiesen, and Dean Chen for useful discussions. Y.H.\ acknowledges support by the Japan Society for the Promotion of Science KAKENHI Grant No.~JP26K17155. W.N.\ and G.W.\ acknowledge support by the Deutsche Forschungsgemeinschaft (DFG, German Research Foundation) under Germany's Excellence Strategy --- EXC 2121 ``Quantum Universe'' --- 390833306. This work has been partially funded by the Deutsche Forschungsgemeinschaft (DFG, German Research Foundation) --- 491245950.


\bibliographystyle{JHEP}
\bibliography{references}

\end{document}